\documentclass[sigconf]{acmart}
\usepackage{multirow} 
\usepackage{subfig}
\usepackage{cleveref}
\usepackage{booktabs}
\usepackage{array}
\usepackage{tabularx}
\newfloat{floatquote}{tbp}{loq}
\floatname{floatquote}{Prompt Text}
\crefname{floatquote}{quote}{quotes}
\Crefname{floatquote}{Supplementary Text}{Quotes}
\AtBeginDocument{%
  }

\setcopyright{acmlicensed}
\copyrightyear{2026}
\acmYear{2026}
\acmDOI{XXXXXXX.XXXXXXX}

\acmConference[Conference acronym 'XX]{Make sure to enter the correct
  conference title from your rights confirmation email}{June 03--05,
  2018}{Woodstock, NY}
\acmISBN{978-1-4503-XXXX-X/18/06}
\begin{document}

\title{LLM Personas as Creative Partners: How Synthetic Stakeholder Roles Shape Video-Based Ideation}

\author{Tianhao He}
\affiliation{%
  \institution{Delft University of Technology}
  \streetaddress{Landbergstraat 15}
  \city{Delft}
  \postcode{2628 CE}
  \country{The Netherlands}}
\email{t.he-1@tudelft.nl}

\author{Yonghao Hu}
\affiliation{%
  \institution{Delft University of Technology}
  \streetaddress{Landbergstraat 15}
  \city{Delft}
  \postcode{2628 CE}
  \country{The Netherlands}}
\email{yonghao.hu.official@gmail.com}

\author{Ruben Jöres}
\affiliation{%
  \institution{Delft University of Technology}
  \streetaddress{Landbergstraat 15}
  \city{Delft}
  \postcode{2628 CE}
  \country{The Netherlands}}
\email{ruben.joeres@mailbox.org}

\author{Evangelos Niforatos}
\affiliation{%
  \institution{Delft University of Technology}
  \streetaddress{Landbergstraat 15}
  \city{Delft}
  \country{Netherlands}}
\email{e.niforatos@tudelft.nl}

\author{Gerd Kortuem}
\affiliation{%
  \institution{Delft University of Technology}
  \streetaddress{Landbergstraat 15}
  \city{Delft}
  \postcode{2628 CE}
  \country{The Netherlands}}
\email{g.w.kortuem@tudelft.nl}
\renewcommand{\shortauthors}{He et al.}

\begin{abstract}
Large Language Models (LLMs) are increasingly used to support video-based ideation, yet little is known about how the conversational role an LLM adopts shapes that support. In a between-subjects experiment with 40 design practitioners, we compared three conditions: the Bus Driver role, representing a stakeholder persona, the Colleague role, representing a co-designer persona, and a generic Baseline. While the role-specific conditions generated more relevant and realistic ideas than the Baseline condition, the Bus Driver condition generated more specific ideas than the Baseline. The mean change in empathy was more positive in both role-specific conditions than in the Baseline condition. Trust was found to be equally high across all three conditions and the analysis of idea provenance suggested a conditional role-dependency of idea generation. Role-based epistemic framing is proposed to explain why persona roles shape grounded information into different actions by serving as an evidence-bounded scaffold in ideation.
\end{abstract}



\begin{teaserfigure}
    \centering
    \includegraphics[width=.55\textwidth]{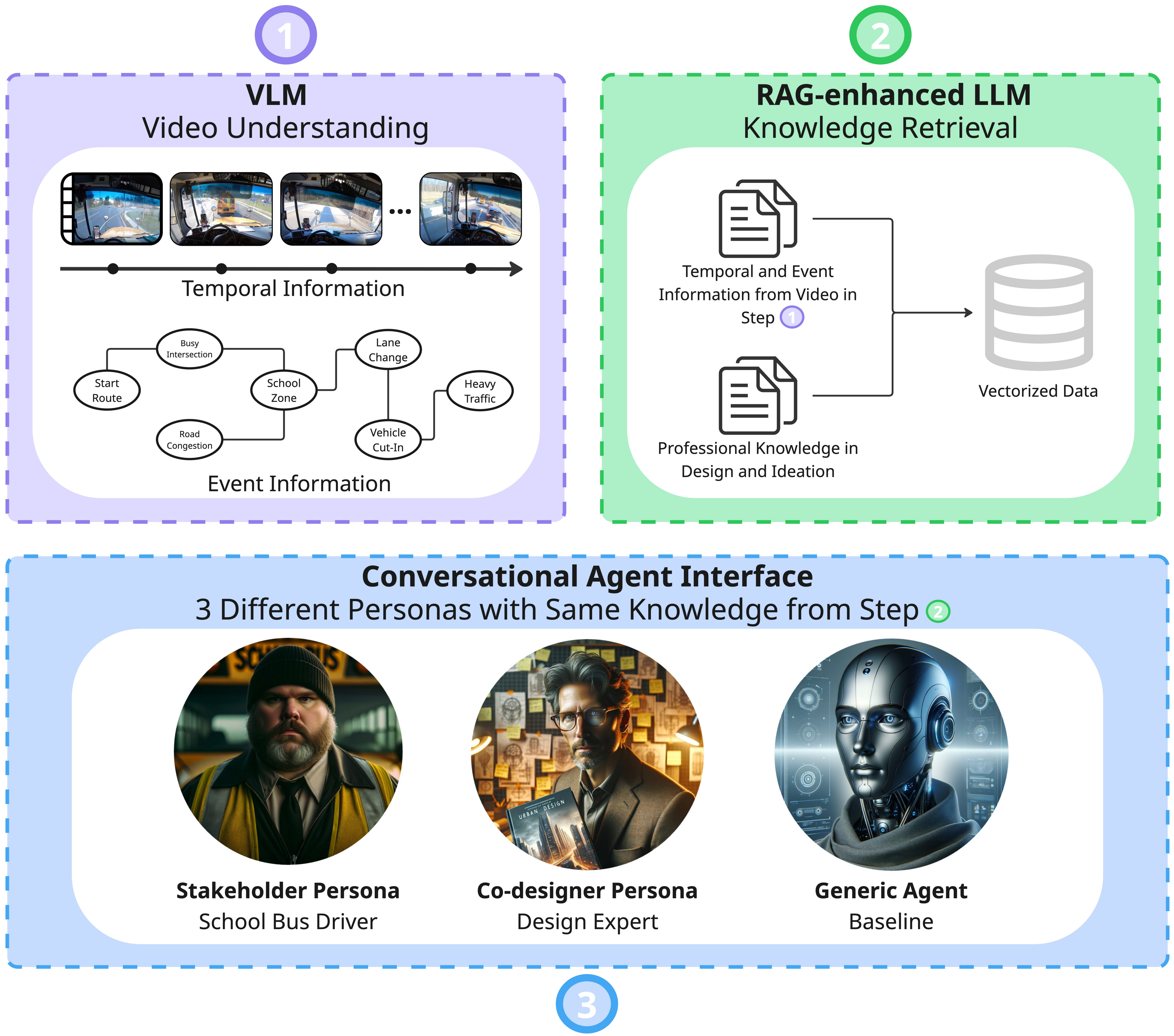}
    \caption{Overview of the persona-based GenAI pipeline derived from \textit{DesignMinds} \cite{he2025designminds}, with three key components: Vision Language Model (VLM)-based video understanding, Retrieval-Augmented Generation (RAG)-enhanced retrieval of video and professional knowledge, and Large Language Model (LLM)-based conversational agents conditioned by three personas.}
    \Description{Three-step GenAI pipeline with persona conditions. Step 1 shows a vision-language model extracting temporal frames and event information from a school bus driving video. Step 2 shows a RAG-enhanced large language model retrieving video-derived context and professional design knowledge from vectorized data. Step 3 shows three conversational agent conditions: a school bus driver stakeholder persona, a professional co-designer persona, and a generic agent baseline.}
    \label{fig:persona_pipeline}
\end{teaserfigure}


\maketitle

\section{Introduction}
\label{sec: introduction}
Ideation is a core activity in design practice, where designers generate creative concepts grounded in user needs and contexts. To support this process, practitioners often rely on rich, situated materials that help them observe and interpret user behaviours. With the democratization of video recording devices, access to such materials, particularly video data, has become ubiquitous. Designers often use handheld cameras to capture ethnographic videos \cite{meier2021video}, recordings of people in their natural environments, to gain deeper insights into user behaviours and needs. Such videos support designers in identifying pain points and generating ideas by allowing them to observe users "in situ" \cite{jacob_design_2007}. Ideating with video also enables designers to revisit, slow down, and collaboratively analyse moments of interaction and reveal nuances of user behaviour that often remain hidden in text-based observations or verbal accounts \cite{simonsen1997using, tatar1989using}. However, increasingly lengthy recordings also introduce challenges for design. Real-world footage is often long and unstructured which requires substantial time and effort from practitioners to examine details \cite{jordan1995interaction, simonsen1997using}. Moreover, extracting meaningful insights from raw video and transforming them into actionable design knowledge is a complex process \cite{mackay2024videoclipper} that relies on collaborative interpretation and contextual grounding. Prior work has sought to ease video-based ideation through attempts such as ethnographic "video specs" \cite{buur2010ethnographic} that translate footage into actionable design constraints; video prototyping \cite{vertelney_1989, mackay1988video}, which communicates envisioned user interactions; and participatory data sessions \cite{jordan1995interaction}, which support shared data interpretation. Yet, these practices remain challenging. It requires extracting the video's context and having the professional expertise to translate it into actual designs.

The challenges suggest that video-based ideation does not only require analysing visual material, but also interpreting it through relevant design perspectives. In reality, design ideation often involves multiple stakeholders with diverse expertise and experiences \cite{boaz2018engage}. Frontline practitioners can describe how problems arise and share operational constraints in everyday work \cite{sanders2008co, abras2004user, brysch2024process, goodman2011understanding}, while co-designers can help reframe problems and propose alternative directions \cite{steen2011benefits, kleinsmann2008barriers, tomico2011designers}. Such stakeholder diversity can enrich ideation by broadening the design space, grounding ideas in lived contexts, and supporting acceptance of design outcomes \cite{mitchell2016empirical, antonini2021overview, cockbill2019assessment, trischler2018value}. However, involving diverse stakeholders in video-based ideation sessions is not always feasible due to practical constraints such as recruitment, availability, and the effort required to coordinate participation \cite{botero2020getting, elsayed2023exploring, spiel2018micro}. 

Recent advances in Generative AI (GenAI), such as Large Language Models (LLMs), provide designers with new ways to create persona-based agents that can act as stakeholder proxies and offer situated perspectives in ideation \cite{park2022social, de2025user, liu2024personaflow}. Prior work has explored the use of LLM-based personas to support design, such as expanding possible design directions \cite{chandrasegaran2025synthetic}, synthesizing user information \cite{choi2025proxona}, and enabling more interactive forms of feedback and reflection \cite{ha2024clochat}. Alongside LLM-based personas, other GenAI models such as Vision-Language Models (VLMs) also provide opportunities to ease the exploration and sensemaking from video \cite{NEURIPS2023_9a6a435e, zhang2023video, zhang2024vision}. For example, Maaz et al. showed that VLMs can understand video content and provide detailed descriptions through conversational interaction \cite{maaz2024video}. Building on such capabilities, prior work has begun to develop specialized GenAI pipelines that help designers explore video materials and support ideation. He et al. \cite{he2025designminds} developed DesignMinds, which combines VLM-based video understanding with LLM-based reasoning to transform video content into textual descriptions and support designers in extracting information and generating ideas from video materials. Collectively, these studies suggest that GenAI can support video-based ideation in two ways: LLM-based personas provide stakeholder-like perspectives in idea generation, and VLM-augmented systems support designers in extracting and reasoning about information from video materials.

However, these two strands of work have largely been studied in isolation from each other, with limited attention to how differentiated LLM persona roles may shape video-based design ideation \cite{chandrasegaran2025synthetic, he2025designminds}. While prior work has explored LLM personas for design support and VLM-augmented systems for video-based ideation, little empirical work has systematically compared how different persona roles shape designers' interaction with video-grounded design materials. There is reason to expect that the role matters even when the information does not change. People apply social scripts to computers on the basis of minimal cues \cite{nass1994computers}, and a role is such a cue: it signals what kind of knowledge the agent is expected to provide, which questions are appropriate to ask it, and how its answers should be used. We refer to this as \textit{role-based epistemic framing} \cite{hammer2000resources}. If this framing operates, then different LLM personas with identical access to a video and a knowledge base should lead designers to interpret and mobilise that material differently. This paper tests that proposition. We extend a retrieval-grounded video-ideation pipeline with persona-conditioned conversation and hold the model, the video understanding, and the knowledge base constant while varying only the agent's role. We investigate how different LLM personas shape designers' ideation outcomes, empathic understanding of users, and trust and behavioural reliance during AI-assisted co-ideation. Specifically, this paper makes the following contributions:

\begin{itemize}
\item We operationalize LLM persona roles as synthetic stakeholder proxies in a video-based design ideation system.
\item We empirically compare how different persona conditions influence ideation outcomes, empathic understanding of stakeholders, and trust and behavioural reliance in AI-assisted co-ideation.

\item We provide design implications for treating role framing as a low-cost design variable in GenAI ideation tools.
\end{itemize}

\section{Related Work}

\subsection{Video-Based Design Ideation and GenAI-Supported Sensemaking}
Ideation is a critical stage in the creation of design solutions. In the early phases of a design, ideation begins to cover production and subsequent refinement of outcomes, problem statements, and solutions gleaned from case analysis. According to Dorst et al. \cite{dorst2001creativity}, ideation is a central and non-negotiable activity in which "problem space" and "solution space" co-evolve with designers engaging in constructing both spaces in a series of analysis, synthesis, and evaluation cycles. In a similar tradition, Gonçalves and Cash \cite{gonccalves2021life} state that ideation is "one of the most studied activities in design research" for idea generation and evaluation. Within this process, video has become a widely adopted material for ideation. Compared to text-based and audio content, ideating from video allows designers to access more situated understandings of user practices. As Ylirisku and Buur \cite{ylirisku2007designing} argue, incorporating video into ideation is fundamental for understanding users' needs, as it captures nuanced details that textual descriptions often miss, and can provide practitioners with a more immersive experience to support sensemaking. Specifically, designers use video recordings to explore and generate design ideas by observing user behaviours and interactions with prototypes \cite{mackay1999video, tatar1989using}, and to employ video as "tangible arguments" when communicating ideas to stakeholders \cite{buur2000video}. Similarly, Tatar \cite{tatar1989using} argues that observation through video plays a fundamental role in the early stages of design. The practice serves as a key mechanism for capturing real-world user practices that inform and shape designers' decisions. As designers increasingly rely on video as a crucial ideation material, the volume and complexity of video data have also grown. 

In parallel, recent advances in Generative AI have demonstrated strong potential to augment a wide range of creative tasks in professional practice \cite{yuan2022wordcraft, chung2022talebrush, gero2023social, dhillon2024shaping}. This convergence has drawn the attention of design researchers to the use of Generative AI for supporting video-based ideation. Prior studies have shown that specialized Generative AI tools can assist with video review and the synthesis of insights into actionable design ideas in real-world practice. For instance, the \textit{DesignMinds} framework proposed by He et al. \cite{he2025designminds}, demonstrated that combining visual understanding from VLMs with linguistic reasoning from LLMs under a fixed design role can improve the efficiency and effectiveness of video-based ideation across diverse design contexts. Similarly, other research explored LLMs and VLMs that extract information from ethnographic videos into structured representations, such as mind maps, to support early-stage design synthesis and ideation workflows \cite{he2025great}. Beyond information extraction, prior empirical studies further shown that, when paired with carefully designed interaction frameworks, LLMs can support both the divergent phase of idea generation and the convergent phase of idea selection in real-world design practice \cite{shaer2024ai}. At the same time, prior work also shows that AI support in ideation is not always beneficial. GenAI can shape the design space that users explore, sometimes supporting inspiration but also sometimes increasing fixation or reducing originality \cite{wadinambiarachchi2024effects}. As such, GenAI-supported sensemaking depends not only on the capability and complexity of algorithms, but also on how the interaction is framed and how designers are guided to engage with AI tools. Existing video-based GenAI tools have primarily treated AI as a generic design collaborator. Less is known about how the GenAI's conversational role and persona may shape designers' interpretation of video, the types of ideas they generate, and the way they engage with design context during ideation.

\subsection{From Human Stakeholders to LLM Personas as Empathic Design Partners}
\label{sec:related-personas}
Design ideation is often not an individual activity. Instead, ideas are commonly negotiated and refined through interactions among multiple stakeholders \cite{muller2003participatory}. In participatory design \cite{schuler1993participatory} and co-design \cite{steen2013co} practices, stakeholders such as frontline practitioners and domain experts are often involved during the ideation stage. Prior research \cite{steen2011benefits, tomico2011designers} showed that the involvement of multiple situated stakeholders helps designers to frame problems and generate more situated solutions. In particular, Sanders et al. \cite{sanders2008co} highlighted the need for collaboration and involvement of end-users in the design ideation practice as active stakeholders, rather than only considering them as evaluators of design solutions and approaches. Additionally, the engagement of domain specialists as co-designers alongside the primary designer during the design ideation process can facilitate professional expertise and shared inspirations among all stakeholders. As indicated by Hansen et al. \cite{hansen2019participatory}, this process also improves knowledge alignment and eventually has positive impacts on design outcomes. Additionally, stakeholder participation is also closely connected to empathy in that of in design. Prior research \cite{sanders2002user, vines2013configuring} indicates that users and stakeholders should not merely be involved as sources of requirements, but as contributors whose feelings and experiences can shape design decisions. In this sense, empathic understanding during ideation can guide what designers attend to, how they interpret user needs, and how they judge whether a proposed solution is desirable and meaningful for users affected by it.

However, involving stakeholders in ideation is not always straightforward. Besides logistical challenges such as unequal participation, accessibility barriers, and institutional constraints \cite{botero2020getting}, stakeholder engagement is also a "micro-ethical" issue that requires additional effort such as safeguarding and responsibility from practitioners in real-world settings \cite{elsayed2023exploring, spiel2018micro}. These challenges have motivated researchers to explore alternative forms of stakeholder representation, such as online collaboration and crowdsourcing \cite{vines2013configuring}. For example, Walsh et al. introduced DisCo \cite{walsh2012disco}, an online co-design tool that supports collaboration between children with special needs and adult designers through asynchronous conversation and drawing to mitigate constraints related to stakeholders' location. Similarly, Ma et al. \cite{ma2015exiting} demonstrated that online collaborative tools can effectively support early-stage users' feedback collection in design ideation. Building on these approaches, recent work has begun to explore LLM personas as another form of stakeholder representation in design. For example, Gu et al. \cite{chandrasegaran2025synthetic} employed an LLM-based synthetic user persona with humanistic characteristics, backgrounds, and values to support human designers working on real-world design problems. Their findings suggest that engaging with such digital personas helps designers sustain ideation and refine ideas through dialogue. Similarly, Choi et al. introduced Proxona \cite{choi2025proxona}, an LLM-powered sentiment agent that adopts an information-organizing persona to converse with human creators and helps them effectively interpret user feedback and inform ongoing design strategies. In addition, other researchers \cite{park2022social} used LLMs to expand design exploration by generating extreme user personas and simulated negative feedback for designers to iteratively refine their prototypes in edge cases. More recent work on LLM personas shows that persona customization can influence interaction quality, users' emotional connection to the agent, perceived competence, and willingness to continue interacting with the system \cite{ha2024clochat}. Together, this work suggests that LLM personas can make stakeholder perspectives more interactive and conversational during design ideation. Different stakeholder roles also carry different kinds of epistemic authority. Frontline practitioners are credited with \textit{experiential} authority grounded in lived experience \cite{borkman1976experiential, voronka2016politics} and expert co-designers are credited with authority over method and generation. Such attributions shape whose contributions people seek and rely on \cite{kruglanski2005says}. Yet prior research has not fully explained how variations in persona roles influence designers' empathic understanding of stakeholders, particularly in tasks where designers must interpret situated practices, user emotions, and constraints from video materials. This leaves open an important question of how persona-based AI support shapes not only the generation of ideas, but also designers' orientation toward the user experiences represented in the design material.

\subsection{Trust and Behavioral Reliance in Persona-Based Human-AI Co-Ideation}
Previous research started exploring the use of LLM-generated personas as interactive stakeholder proxies during the ideation stage of design. However, this line of work also raises concerns. Inappropriate calibration of LLMs in creative tasks may negatively affect users' trust \cite{parasuraman1997humans} and their sense of agency in decision-making \cite{jakesch2023co}. Prior research \cite{amabile2011componential} indicates that autonomy and intrinsic motivation are key driving forces in ideation tasks. Creative workers tend to perform better when they experience higher self-directed choice and control, rather than externally imposed direction \cite{ryan2000self}. In collaborative ideation, trust further supports task exploration by providing psychologically safe conditions under which practitioners are more willing to share tentative ideas and challenge assumptions \cite{edmondson1999psychological}. Effective human-AI co-ideation therefore depends on calibrated trust in AI tools among human collaborators. Prior work by Lee and See \cite{lee2004trust} shows that trust shapes reliance, and miscalibration can lead to misuse, such as overreliance, or disuse, such as rejection of AI suggestions. Appropriately calibrated trust can enable reliance that supports both performance and accountability in AI-empowered work. Research on algorithm aversion \cite{dietvorst2015algorithm} also echoes this claim by showing that people may reject AI-generated advice after observing errors, even in cases where algorithms outperform humans. In addition, understanding the appropriate level of trust that creative workers hold toward AI tools cannot rely on a single source of evidence. It should also be examined from observing user behaviours during interaction. In creative work, human-AI co-ideation can involve different forms of reliance: users may accept AI suggestions directly, adapt them into their own solutions, or treat AI as a supportive collaborator \cite{oh2018lead}. Through interaction, users may also challenge or reject AI suggestions, especially when their own intuition conflicts with AI recommendations \cite{chen2023understanding}. Furthermore, designers may seek additional evidence and explanation before using AI-generated ideas, as explanations are most useful for reliance when they help users verify whether the AI's output is appropriate \cite{fok2024search}. 

Furthermore, LLM personas may play an important role in affecting calibrated trust and behavioural reliance, as persona cues can signal different forms of capability and intention in design idea generation. Ha et al. \cite{ha2024clochat} show that persona customization in LLMs can improve interaction quality by supporting emotional bonds, more dynamic dialogues, and users' willingness to continue interacting with the agent. Metzger et al. \cite{metzger2024empowering} further show that communicative style in conversational agents can influence trust in interaction, with authoritative style increasing perceived trustworthiness more effectively than limitation disclaimers alone. Additionally, Cohn et al. \cite{cohn2024believing} show that anthropomorphic cues from agents, such as modality and first-person language, can influence perceived accuracy and risk perception. Similarly, Hu et al. \cite{hu2021dual} show that perceived humanness in conversational AI is connected to trust, but that this effect depends on whether users perceive the system as both expressive and able to understand them. Accordingly, our study incorporates trust and behavioural reliance as key measurement factors. Accordingly, trust and behavioural reliance are important factors for understanding persona-based human-AI co-ideation. Together with the challenges of video-based AI co-ideation and stakeholder-oriented empathy, this motivates the need to examine LLM personas as interactional roles that may shape the ideation process. Empirical work is therefore needed to compare how different LLM persona roles affect ideation outcomes, empathic understanding, trust, and behavioural reliance in video-based design tasks. As such, we conducted a user study in which designers completed a video-based ideation task with an LLM agent adopting one of three personas. Through this study, we examine how designers interact with persona-based LLMs in creative tasks grounded in video materials.


\section{Study}

We evaluate how different LLM personas within a GenAI pipeline for video understanding shape designers' video-based ideation processes. Specifically, we conduct a between-subjects study to examine how designers interact with and are influenced by different LLM personas that act as synthetic stakeholder proxies during ideation. In the study, we measure the quality of designers' ideation outcomes, their empathic understanding of users represented in the design case, and their perceived trust and behavioural reliance toward AI-generated suggestions. We also analyse conversation logs to understand how designers engage with different persona roles during co-ideation.

We adopt a real-world video-based design case centred on bus drivers' daily work and the challenges they encounter while driving. Based on this design case, we create three conditions in the GenAI system: (1) a school bus driver persona that speaks as the stakeholder confronted with the problem in the video; (2) an experienced co-designer persona that speaks as a senior design colleague; and (3) a generic agent as the baseline condition. We formulate the following Research Questions (RQs):

\begin{description}
   \item[RQ1.] \textit{How do different LLM persona roles influence designers' ideation outcomes in video-based ideation?}
   
   Ideation outcomes are crucial in creative design tasks. As a cognitive process of generating ideas, divergent thinking involves generating multiple possible solutions to open-ended problems by exploring diverse directions from established concepts. As indicated by Guilford \cite{guilford1967creativity, guilford1957creative}, divergent thinking requires creators to avoid fixation on the most obvious solutions. To evaluate ideation outcomes, Dean et al. \cite{dean2006identifying} introduced a consistent and multidimensional way to measure creative ideas through dimensions such as novelty, workability, relevance, and specificity. In parallel, Shah's work on goal priming \cite{shah2003automatic} suggests that representations of socially meaningful others can activate associated goals and influence task performance. Building on these ideas, \textbf{H1: we expect ideas generated in the role-specific conditions to be rated as more relevant, feasible, and specific than those in the Baseline condition, because role framing foregrounds contextual goals and constraints \cite{hammer2000resources, nass1994computers, shah2003automatic}. Consistent with evidence that AI support tends to align ideas with existing framings rather than expand the search space \cite{wadinambiarachchi2024effects}, we do not expect differences in novelty.}

   \item[RQ2.] \textit{How do different LLM persona roles influence designers' empathic understanding of stakeholders represented in the video?}

   Empathy drives designers to understand users' experiences and transform this understanding into potential design solutions and concepts \cite{postma2012challenges}. In co-design ideation, empathy is developed through processes such as "stepping into and out of" users' experiences \cite{kouprie2009framework}, involving stakeholders in the design process, learning from lived experiences, receiving feedback, and iterating ideas \cite{wacnik2025participatory, vink2018integrating, visser2008stimulating, leonard1997spark}. Expanding on this framework, LLM personas can be considered lightweight tools for supporting stakeholder perspective-taking in ideation \cite{chandrasegaran2025synthetic, shin2024understanding}. 
   Prior work has shown that dialogue with an LLM persona can sustain empathy while designing for another person \cite{lo2025noel}. Thus, \textbf{H2: we expect a more positive change in state empathy in the role-specific conditions than in the Baseline condition. Because the proposed mechanism is perspective-taking \cite{kouprie2009framework}, we expect the effect to be most visible in cognitive empathy.}

   \item[RQ3.] \textit{How do different LLM persona roles shape designers' trust and behavioural reliance during AI-assisted co-ideation?}
   
   When ideating with a new AI-augmented tool, an appropriate level of trust can help designers engage with AI suggestions while integrating them with their own thinking. With calibrated trust and reliance, designers neither treat AI-generated suggestions as authoritative black-box outputs nor reject useful AI support altogether \cite{lee2004trust,parasuraman1997humans, jansson1991design,wadinambiarachchi2024effects}. At the same time, users' trust and reliance are affected not only by the quality of system outputs, but also by how the system presents its role and communicates with users \cite{lee2004trust,rheu2021systematic, chandrasegaran2025synthetic}. As such, the role and narrative framing of AI-augmented tools may influence trust calibration because they shape how designers interpret the relevance and authority of AI responses. \textbf{H3: we hypothesize that, compared with a generic agent, the bus-driver and co-designer personas will shape designers' perceived trust and behavioural reliance in different ways}. \textbf{Specifically, the bus-driver persona may strengthen trust through perceived contextual relevance and benevolence, while the co-designer persona may strengthen trust through perceived professional competence. We further expect these differences in perceived trust to be reflected in designers' behavioural reliance during interaction}.

\end{description}

\subsection{Pre-study Checks: System Readiness and Persona Manipulation}
The GenAI tool used in this study is an extension of previous research on understanding videos and ideation pipelines for design purposes \cite{he2025designminds}. In this study, we extended their approach through the use of personas in the conversation and applied this pipeline for video-based ideation. Before conducting the main study, we performed three pre-study checks to examine whether the tool functioned as intended in the current context as indicated in Fig. \ref{fig:persona_pipeline}: (1) the system's ability to accurately capture events in the video based on temporal and semantic understanding; (2) whether the contextual information retrieved from the knowledge base was relevant and faithful; and (3) whether the three persona conditions produced distinguishable conversational behaviours.

\subsubsection{Video Understanding.}
First, we examined whether the video-understanding component adopted from \textit{DesignMinds} could identify and describe key events in the video. Following He et al. \cite{he2025designminds}, who incorporated a VLM to preprocess video materials for design ideation, we used \texttt{Gemini-3.5-Flash}\footnote{\url{https://ai.google.dev/gemini-api/docs/models/gemini-3.5-flash} (last accessed: \today)} to process the school bus driving video \footnote{\url{https://youtu.be/0QprT7uhaIk?si=-FBmPbjGrUX2Bw2y} (last accessed: \today)} used in this study and generate a detailed event log. We then asked two human annotators to watch the video independently and create reference event logs with event descriptions (human annotator 1: \textit{n} = 11; human annotator 2: \textit{n} = 12) and corresponding time intervals. We treated each event as a temporally bounded segment and used temporal Intersection over Union (tIoU) \cite{pan2026ufvideo, caba2015activitynet} to evaluate whether the model-generated timestamps aligned with the human-coded intervals. The average tIoU between the model-generated event log and the two human-coded logs was .675 and .790, respectively. As a reference, the average tIoU between the two human annotators was .801. These indicate that the model-generated temporal segmentation was aligned with human annotations. Additionally, we further evaluated the semantic similarity between the model-generated event descriptions and the human annotations using BERTScore \cite{zhang2019bertscore}. As shown in Table~\ref{tab:video-grounding-check}, the mean BERTScore values between the model-generated descriptions and the two human-coded descriptions were .887 and .910, respectively. The system also captured most key events identified in the reference annotations, with an average event recall of 82.1 \%. These results together indicate that the video understanding component in the GenAI system could process meaning information from video.
\begin{table*}[t]
\centering
\caption{Temporal and semantic video grounding results in pre-study validation.}
\label{tab:video-grounding-check}
\begin{tabular}{lccc}
\toprule
Comparison & Mean tIoU & Mean BERTScore & Event Recall \\
\midrule
VLM vs. Human Annotator 1 & .675 & .887 & 78.5 \% \\
VLM vs. Human Annotator 2 & .790 & .910 & 85.7 \% \\
Human Annotator 1 vs. Human Annotator 2 & .801 & .860 &  - \\
\bottomrule
\end{tabular}
\Description{Pre-study validation results comparing VLM-generated video event grounding with two human annotations. Against Human Annotator 1, the VLM achieved a mean tIoU of 0.675, a mean BERTScore of 0.887, and event recall of 78.5 percent. Against Human Annotator 2, it achieved 0.790, 0.910, and 85.7 percent, respectively. Agreement between the two human annotators was 0.801 for mean tIoU and 0.860 for mean BERTScore. Event recall was not calculated.}
\end{table*}

\subsubsection{Knowledge Retrieval.}
Second, we examined whether the information retrieval component with retrieval-augmented generation (RAG) \cite{lewis2020retrieval}, could provide faithful contextual information for our study. We implemented the RAG pipeline with \texttt{LangChain} \footnote{\url{https://docs.langchain.com/} (last accessed: \today)} and used \texttt{GPT-5} \footnote{\url{https://platform.openai.com/docs/models/gpt-5} (last accessed: \today)} through API as the conversational LLM. We embedded two domain documents in the knowledge tank: the \textit{New Jersey Commercial Driver License Manual} \cite{manual2005commercial} for school bus driving knowledge, and the \textit{Human Factors Design Guidance for Driver-Vehicle Interfaces} \cite{campbell2016human} for design knowledge. We generated 22 retrieval test questions linked to video segments which require information from the knowledge base. We also included 3 trap questions that could not be answered from the knowledge base for checking LLM's hallucination \cite{huang2025survey}. To evaluate, we recorded the first retrieval output and checked its Precision@1 \cite{qi2024long2rag} measure to check whether the correct ground-truth section was retrieved. The RAG component retrieved the expected source for 24 out of 25 questions with a score of .96. In addition, the RAG-augmented LLM also refused all three trap questions. As such, this indicates that the component of information retrieval in the GenAI system can provide faithful contextual grounding.

\subsubsection{Persona Distinctiveness.}
Third, we examined whether the three personas indicated in Fig. \ref{fig:persona_pipeline} produced distinguishable conversational behaviours together with VLM component and RAG-enhanced LLM. We created 5 standardized prompts based on the design scenario and generated responses from each persona condition (\textit{n} = 15 with 5 each in 3 personas). The responses were randomized and the persona labels were removed. Five independent human raters were then asked to distinguish the personas based on the generated answers. Fleiss' kappa was run to determine the inter-rater agreement among the raters. The result showed almost perfect agreement between practitioners' judgements, \(\kappa = .880\) (95 \% CI, .767 to .993), \(p < .001\). To further verify the linguistic divergence of the generated answers, 3 ANOVAs were conducted with persona condition as the independent variable. The dependent variables were three Empath-based lexical categories \cite{fast2016empath}: first-person pronouns, emotion words, and cognitive words. The results showed statistically significant differences between personas and all lexical categories (first-person pronouns: \(F(2,12) = 29.89, p < .001\); emotion words \(F(2,12) = 10.02, p = .003\); and cognitive words: \(F(2,12) = 22.39, p < .001\)). As a result, these suggest that the persona manipulation produced recognizable and linguistically distinct conversational behaviours for the main study.


\subsection{Participants}
We recruited 40 participants through a university faculty of design with 22 female and 18 male. We assigned them to one of three between-subjects conditions: Bus Driver ($n = 14$), Colleague ($n = 13$), or Baseline ($n = 13$). Twelve participants had completed a bachelor's degree, 26 a master's degree, and two a doctorate. Participants had a mean age of 26.43 years ($SD = 2.98$). Based on the demographic information collected, they had a mean design experience of 5.34 years ($SD = 2.42$). Their backgrounds included UX/UI and digital-product design, service design, industrial design, and urban design. Thirty-five participants reported being at least moderately familiar with LLM-based tools.
\subsection{Measures}
\label{measures}
\begin{itemize}
\item \textbf{Ideation outcomes (RQ1).}
\newline 
Building on Guilford's foundational model of creativity and divergent thinking \cite{guilford_creativity_1950}, we adopt Dean et al.'s idea-evaluation framework \cite{dean2006identifying} to assess ideation outcomes across four dimensions: 
\begin{itemize}
\item \textbf{Novelty:} the degree to which an idea is ingenious and modifies an existing paradigm \cite{maccrimmon1994stimulating}. Two sub-dimensions are used to assess this construct: \textit{originality} measures the creativity of an idea by assessing its innovativeness in relation to triviality \cite{redmond1993putting}; and \textit{paradigm relatedness} is used to measure if the idea deviates from the current way in tackling the problem \cite{kirton1989adaptors}.

\item \textbf{Feasibility:} the degree to which an idea can be implemented without conflicting the constraints known before implementation \cite{maccrimmon1994stimulating}. It includes \textit{acceptability}, which measures if an idea is socially and legally acceptable \cite{valacich1995effects}, and \textit{implementability}, which measures the feasibility of implementing the idea in the design context \cite{cooper1998some}.

\item \textbf{Relevance:} the degree to which an idea is relevant to the stated problem and able to resolve it \cite{eisenberger2001incremental, kramer1997impact}. It includes \textit{applicability}, which measures if an idea solves the stated problem based on the design brief, stakeholders of the design and the problem context \cite{cady1999team}, and \textit{effectiveness}, which measures the ability of the idea to solve the identified problem  \cite{runco1993judgments}.

\item \textbf{Specificity:} the degree to which an idea is clearly developed in detail rather than being vague or underdeveloped \cite{maccrimmon1994stimulating}. It includes \textit{implicational explicitness}, which measures the ability of an idea to explain the means through which the desired end will be attained \cite{durand1992creativity}, and \textit{completeness}, which measures the sufficiency of information provided by an idea in regard to the key components \cite{besemer1981analysis}.
\end{itemize}

\item \textbf{Empathic understanding (RQ2)}
\newline
We use the State Empathy Scale (SES) \cite{shen2010scale} to measure participants' momentary empathic understanding during the ideation task. The questionnaire is administered twice: before the ideation task (T1) and after the ideation task (T2). This allows us to examine changes in participants' empathic understanding after interacting with the GenAI tool. The scale includes three dimensions: 
\begin{itemize}
\item \textbf{Affective empathy:} the degree to which participants emotionally share or respond to the stakeholder's feelings and experiences \cite{mehrabian1972measure}.
\item \textbf{Cognitive empathy:} the degree to which participants recognize, understand, and take the perspective of the stakeholder \cite{lazarus1991emotion}.
\item \textbf{Associative empathy:} the degree to which participants identify with the stakeholder's situation or experience the design case \cite{preston2002empathy, decety2004functional}.
\end{itemize}

\item \textbf{Trust and behavioural reliance (RQ3)} 
\newline
We use the Human-Computer Trust Scale (HCTS) \cite{gulati2019design,madsen2000measuring} to measure participants' perceived trust toward the GenAI pipeline with different personas. The HCTS comprises four constructs:
\begin{itemize}
\item \textbf{Competence:} participants' perception of the pipeline's ability to reliably process information and support ideation tasks.
\item \textbf{Benevolence:} participants' belief that the pipeline has their interests in mind and can provide effective support.
\item \textbf{Perceived risk:} participants' assessment of the likelihood of inappropriate suggestions.\item \textbf{General trust and reliance:} participants' willingness to depend on the pipeline and trust the information it provides.
\end{itemize}

Additionally, we analyse participants' interaction logs to examine their behavioural reliance on AI-generated suggestions during ideation. Specifically, we code whether participants (1) directly accept AI suggestions, (2) adapt AI suggestions into their own ideas, (3) reject or challenge AI suggestions, or (4) request further evidence, explanation, or grounding before adopting suggestions.

\end{itemize}

\subsection{Procedure}
\label{sec: procedure}
\begin{figure*}
    \centering
    \includegraphics[width=\textwidth]{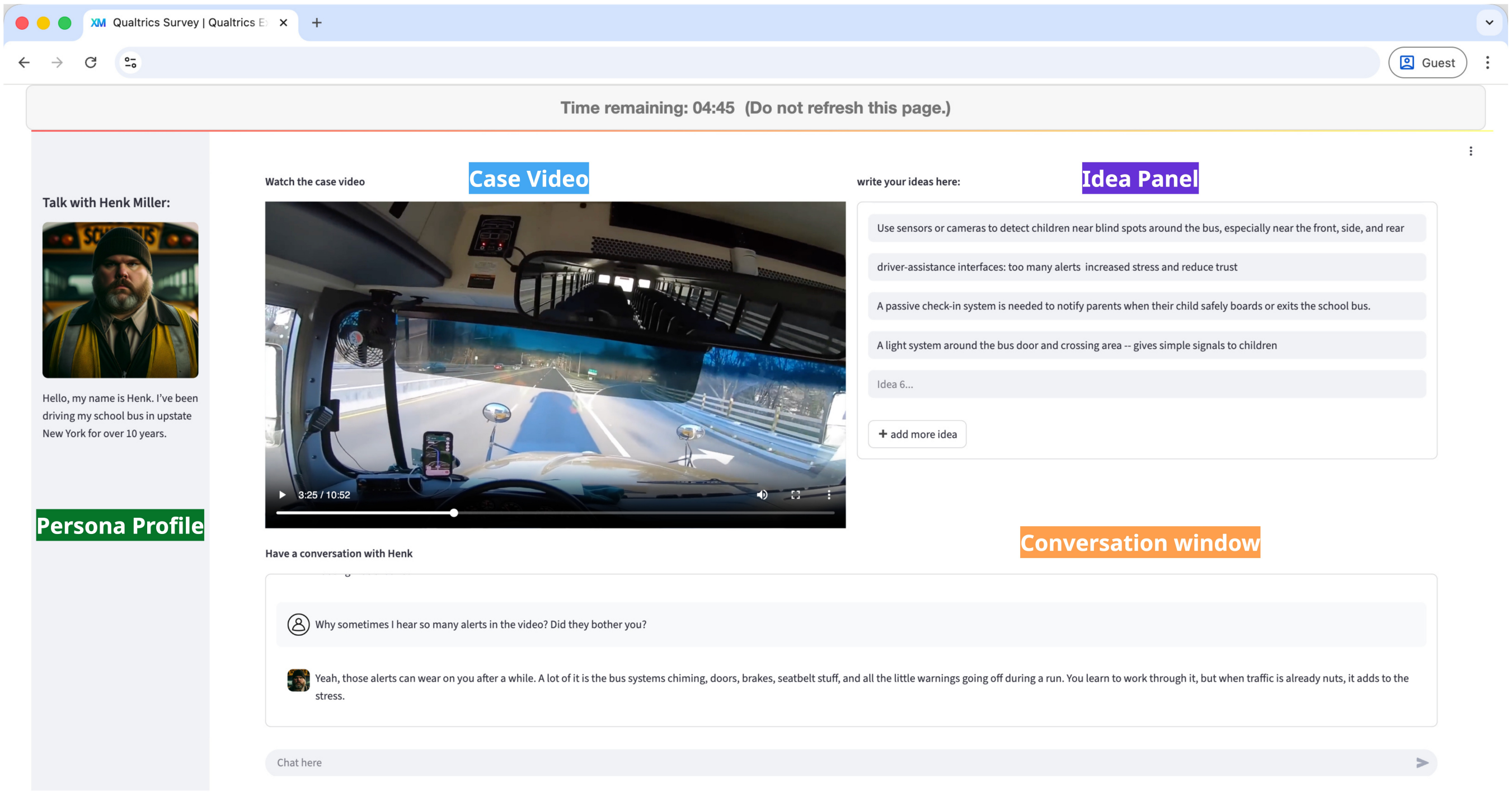}
    \caption{Study interface used in the persona-conditioned GenAI ideation pipeline embedded in the survey. During the main task, participants first read persona profile in the left, then watched a school-bus driving case video, interacted with a persona-conditioned agent in the conversation window, and recorded design ideas in the idea panel.}
    \Description{Annotated screenshot of the study interface. The left panel shows the persona-conditioned agent profile, including an image and short biography of a school bus driver named Henk Miller. The center of the interface shows the school-bus driving case video. The right panel contains an idea panel where participants can write and review design ideas. The lower part of the interface contains a conversation window where participants can chat with the persona-conditioned agent.}
    \label{fig:study_interface}
\end{figure*}

After receiving approval from the university ethical review board, we issued two digital surveys to participants. In the first survey, participants were asked whether they had adequate equipment to complete the study, including a laptop or desktop computer to access the platform and speakers or headphones to hear the audio in the video. Participants then completed the consent form, provided demographic information, and reported their general attitude toward AI. All information was de-identified before participants were assigned to one of the three experimental conditions in the second survey. The second survey contained the main study and lasted approximately 50 minutes. Participants were first introduced to the design context and the aim of the ideation task. They then watched the video for the first time and completed the SES questionnaire (T1) as a baseline measure of empathic understanding after viewing the design context but before interacting with the GenAI tool. This allowed us to separate the effect of watching the video from interacting with the persona-based agent. Next, participants received a brief introduction to the platform interface as shown in Fig. \ref{fig:study_interface}, read the persona card assigned
to their condition (see in \Cref{sec:persona_card}), and received instructions for the ideation task. Participants then spent 20 minutes using the platform to generate design ideas based on the given context. During the task, they could access the video for a second time, interact with a conversational agent adopting one of the three persona conditions shown in Fig. \ref{fig:persona_pipeline}, and record their design ideas in the ideation area of the platform. After the ideation task, participants completed the SES (T2) again to measure post-task empathic understanding. They then completed an HCTS questionnaire to measure the level of trust toward the persona condition assigned. Finally, participants received \texteuro{10} as compensation for completing the study.

\section{Results}
\subsection{Ideation Outcomes (RQ1)}
The participant pool consisted of 40 participants (Bus driver condition: $n = 14$; Colleague: $n = 13$; Baseline: $n = 13$). With respect to the ideation outcome, the resulting corpus consisted of 233 ideation notes produced by 38 participants. The answers of one participant from the colleague condition and one participant from the baseline condition were unavailable due to recording failures. The highest average number of ideas was observed in the bus-driver condition ($M = 7.29, SD = 4.66, Mdn = 5$), followed by the colleague condition ($M = 5.75, SD = 2.38, Mdn = 5.5$) and the baseline condition ($M = 5.17, SD = 3.24, Mdn = 4.5$). Based on the rating criteria provided in \Cref{app:rating-criteria}, three independent raters evaluated 233 ideas across four constructs with eight subdimensions (see \Cref{measures}). Overall inter-rater reliability indicated good agreement among the three raters (ICC(A,3) = .880, 95 \% CI [.769,.932], $F(37,74) = 9.399, p < .001$). 

\begin{figure*}[t]
    \centering
    \includegraphics[width=\textwidth]{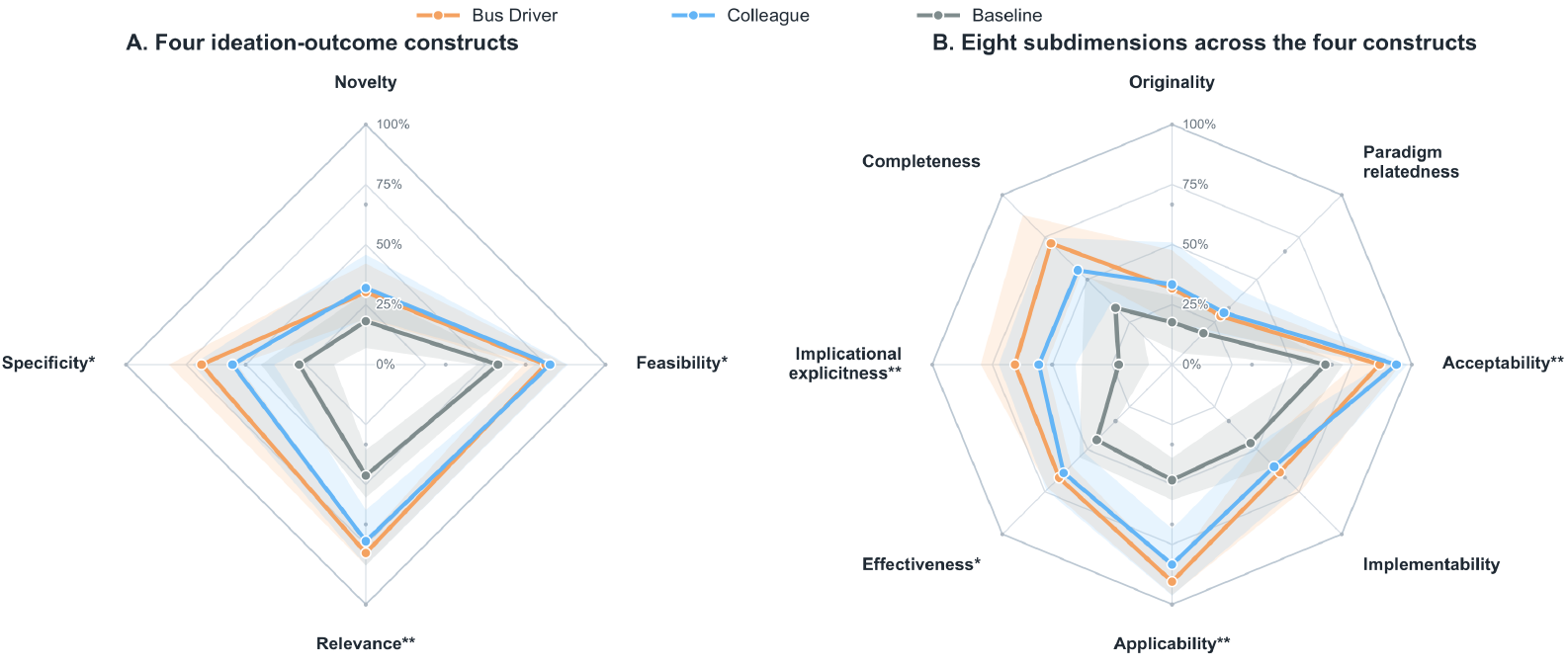}
    \caption{Ideation outcomes across the bus-driver, colleague, and baseline conditions. (a) Mean scores for the four ideation-outcome constructs. (b) Mean scores for the eight corresponding subdimensions. Scores were normalized to the percentage of their respective scale ranges. Shaded areas represent 95 \% confidence intervals. Asterisks indicate significant main effects among the three conditions ($^{*}p < .05$, $^{**}p < .001$).}
    \Description{Two radar charts compare ideation outcomes across the bus-driver, colleague, and baseline conditions. In subplot A, the bus-driver and colleague conditions have similar novelty and feasibility scores, while the bus-driver condition has the highest relevance and specificity scores. The baseline condition has the lowest scores across all four constructs. Subplot B shows a similar pattern across the eight subdimensions, with particularly large differences from the baseline condition in acceptability and applicability.}
    \label{fig:ideation-outcomes}
\end{figure*}

Based on data distributions and assumption checks, a series of one-way ANOVAs and Kruskal-Wallis $H$ tests were conducted. As indicated in \Cref{fig:ideation-outcomes}(a), a significant difference in relevance was found across the three conditions (Kruskal-Wallis $H(2) = 17.682$, $p < .001$). The mean ranks were 25.36 for the Bus Driver condition, 23.71 for the Colleague condition, and 8.46 for the Baseline condition. Dunn-Holm post-hoc comparisons showed that \textbf{relevance was significantly higher in both the Bus Driver ($p < .001$) and Colleague ($p = .001$) conditions than in the Baseline condition}, and no significant difference was found between the Bus Driver and Colleague conditions ($p = .704$). Significant differences were also found for specificity (Kruskal-Wallis $H(2) = 10.235$, $p = .004$) and feasibility (one-way ANOVA, $F(2,35) = 7.159$, $p = .002$, $\eta^2 = .290$). For specificity, the mean ranks were 25.43 for the Bus Driver condition, 20.50 for the Colleague condition, and 11.58 for the Baseline condition. Post-hoc tests revealed that \textbf{participants produced ideation notes with higher specificity in the Bus Driver condition than in the Baseline condition} (Dunn-Holm $p = .004$), whereas the differences between Bus Driver and Colleague ($p = .258$) and between Colleague and Baseline ($p = .097$) were not significant. For feasibility, the mean scores were 3.25 ($SD = 0.53$) for the Bus Driver condition, 3.31 ($SD = 0.39$) for the Colleague condition, and 2.65 ($SD = 0.48$) for the Baseline condition. Tukey HSD post-hoc comparisons showed that \textbf{ideation notes in both the Bus Driver ($p = .008$) and Colleague ($p = .005$) conditions have higher feasibility in rating than in the Baseline condition}.

At the subdimension level, as indicated in \Cref{fig:ideation-outcomes}(b), significant differences were found for acceptability (Kruskal -Wallis $H(2) = 15.596$, $p < .001$), applicability ($H(2) = 20.034$, $p < .001$), effectiveness ($H(2) = 11.331$, $p = .002$), and implicational explicitness ($H(2) = 12.284$, $p = .001$). For acceptability, the mean ranks were 22.61 for the Bus Driver condition, 25.75 for the Colleague condition, and 9.63 for the Baseline condition. Dunn-Holm post-hoc comparisons revealed that \textbf{acceptability was significantly higher in both the Bus Driver ($p = .004$) and Colleague ($p < .001$) conditions than in the Baseline condition}. For applicability, the corresponding mean ranks were 25.82, 23.58, and 8.04, respectively, with \textbf{both the Bus Driver and Colleague conditions showing higher applicability than the Baseline condition} (both $p < .001$), while no significant difference was found between the Bus Driver and Colleague conditions ($p = .598$). Similarly, the mean ranks for effectiveness were 23.79, 23.04, and 10.96, respectively, and \textbf{effectiveness in ideation notes was higher in both the Bus Driver ($p = .007$) and Colleague ($p = .011$) conditions than in the Baseline condition}. Finally, for implicational explicitness, the mean ranks were 25.21, 21.79, and 10.54, respectively, with \textbf{higher scores in both the Bus Driver ($p = .002$) and Colleague ($p = .024$) conditions than in the Baseline condition}.

\subsection{Empathic Understanding (RQ2)}

\begin{figure*}[t]
    \centering
    \includegraphics[width=\textwidth]{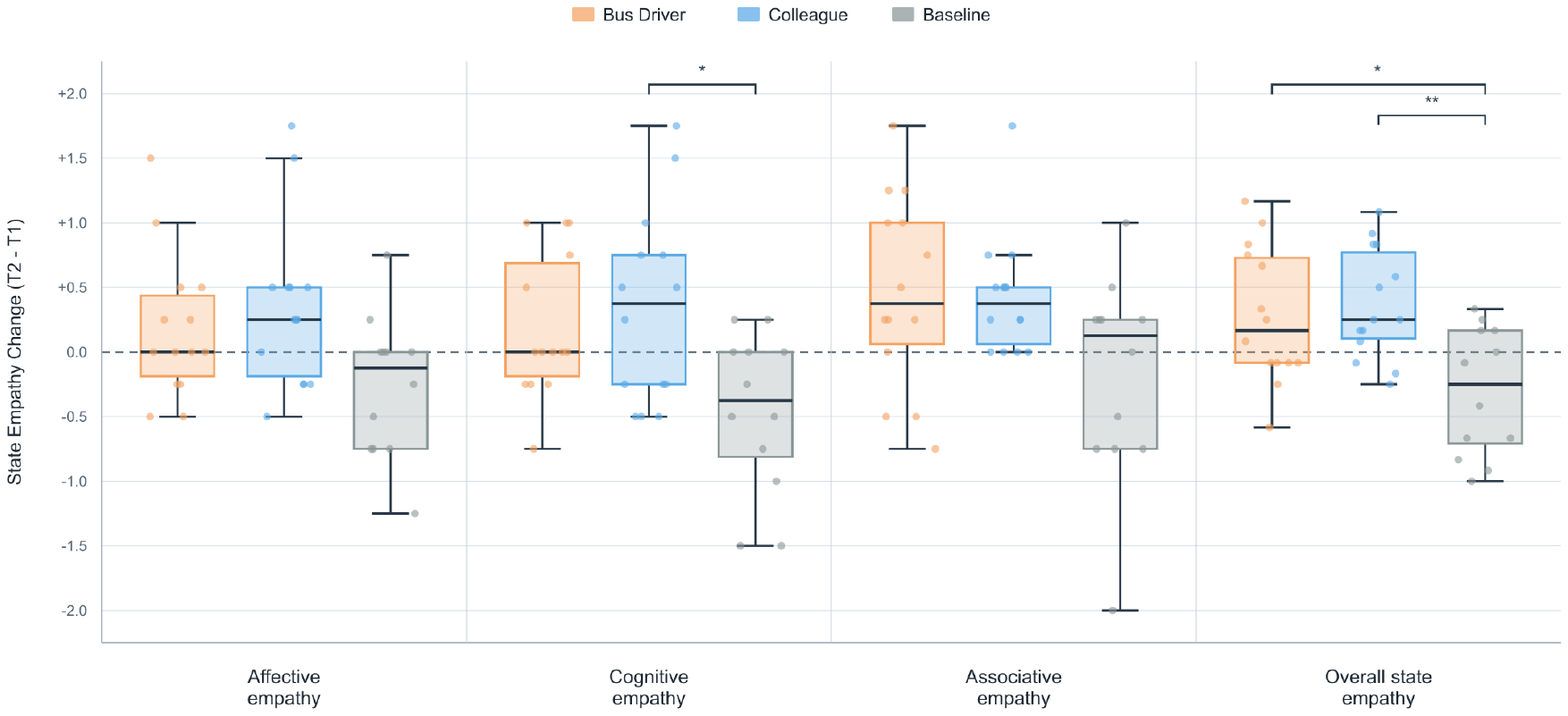}
    \caption{Changes in State Empathy Scale (SES) \cite{shen2010scale} from before (T1) to after (T2) the ideation task across the Bus Driver, Colleague, and Baseline conditions. Changes are shown for affective empathy, cognitive empathy, associative empathy, and overall state empathy. The dashed horizontal line indicates no change from T1 to T2. Individual dots represent participants, boxes indicate the interquartile range with the medians shown by solid horizontal lines. Significant pairwise differences are indicated by brackets ($^{*}p < .05$, $^{**}p < .01$).}
    \Description{Four groups of boxplots showing changes in affective empathy, cognitive empathy, associative empathy, and overall state empathy for the Bus Driver, Colleague, and Baseline conditions. Positive values indicate increased empathy from T1 to T2, and negative values indicate decreased empathy. The Bus Driver and Colleague conditions show more positive changes than the Baseline condition. A significant difference is shown between the Colleague and Baseline conditions for cognitive empathy. For overall state empathy, both the Bus Driver and Colleague conditions differ significantly from the Baseline condition. No significant pairwise differences are indicated for affective or associative empathy.}
    \label{fig:state-empathy}
\end{figure*}

State empathy was first measured at T1 after participants watched the same video presented in \Cref{fig:study_interface}. We used T1 as a pre-task empathy baseline to account for initial individual differences and the influence of video viewing. As a baseline check, no significant difference was observed in T1 across the three conditions (one-way ANOVA, $F(2,37) = 2.194$, $p = .126$, $\eta^2 = .106$). The same scale was administered again at T2 after the main task, and changes in state empathy were calculated by subtracting the T1 scores from the T2 scores (state empathy change = T2 $-$ T1). As shown in \Cref{fig:state-empathy}, a one-way ANOVA showed a significant main effect in the state empathy change across the three conditions ($F(2,37)=7.239$, $p=.002$, $\eta^2=.281$). \textbf{State empathy declined from T1 to T2 in the Baseline condition ($M_{\Delta}=-0.306$, $SD=0.497$), whereas it increased in both the Bus Driver condition ($M_{\Delta}=0.280$, $SD=0.525$) and the Colleague condition ($M_{\Delta}=0.369$, $SD=0.427$)}. Tukey HSD comparisons showed that \textbf{the mean change was more positive in both the Bus Driver condition than in the Baseline condition} ($M_{\mathrm{diff}}=0.585$, 95 \% CI $[0.121,1.050]$, $p=.011$) \textbf{and the Colleague condition than in the Baseline condition} ($M_{\mathrm{diff}}=0.675$, 95 \% CI $[0.210,1.139]$, $p=.003$). No significant difference was found between the Bus Driver and Colleague conditions ($M_{\mathrm{diff}}=0.089$, 95 \% CI $[-0.357,0.536]$, $p=.877$). 

For the 3 subdimensions indicated in \Cref{measures}, a significant main effect was found for cognitive empathy change ($F(2,37)=5.431$, $p=.026$, $\eta^2=.227$). The mean change in cognitive empathy was positive in the Bus Driver ($M_{\Delta}=0.196$, $SD=0.556$) and Colleague ($M_{\Delta}=0.339$, $SD=0.751$) conditions, and was negative in the Baseline condition ($M_{\Delta}=-0.458$, $SD=0.620$). The post-hoc Tukey HSD comparisons indicated that \textbf{the change of cognitive empathy was higher in both the Bus Driver condition than in the Baseline condition} ($M_{\mathrm{diff}}=0.655$, 95 \% CI $[0.032,1.278]$, $p=.038$) \textbf{and the Colleague condition than in the Baseline condition} ($M_{\mathrm{diff}}=0.798$, 95 \% CI $[0.174,1.421]$, $p=.009$). No significant difference was found between the Bus Driver and Colleague conditions ($M_{\mathrm{diff}}=0.143$, 95 \% CI $[-0.456,0.742]$, $p=.830$). Additionally, no significant main effects were observed in other 2 subdimensions of state empathy change across conditions (affective empathy: one-way ANOVA, $F(2,37)=3.701$, $p=.069$, $\eta^2=.167$; associative empathy: Kruskal-Wallis, $H(2)=5.138$, $p=.077$).

\subsection{Perceived Trust (RQ3)}
\label{sec:result_trust}
For the four HCTS constructs indicated in \Cref{measures}, no significant main effect was found for perceived risk (one-way ANOVA, $F(2,37)=0.523$, $p=.597$, $\eta^2=.028$). Similarly, no significant main effects were observed for benevolence (Welch's $F(2,21.97)=0.190$, $p=.828$, $\eta^2=.007$; Bus Driver: $M=3.718$, $SD=0.559$; Colleague: $M=3.833$, $SD=0.387$; Baseline: $M=3.821$, $SD=0.888$), competence ($F(2,37)=0.381$, $p=.686$, $\eta^2=.020$; Bus Driver: $M=3.744$, $SD=0.904$; Colleague: $M=3.476$, $SD=0.725$; Baseline: $M=3.513$, $SD=0.929$), or general trust and reliance ($F(2,37)=0.154$, $p=.858$, $\eta^2=.008$; Bus Driver: $M=3.103$, $SD=1.040$; Colleague: $M=2.905$, $SD=0.810$; Baseline: $M=2.923$, $SD=1.172$). Because the underlying model, retrieval pipeline, and knowledge base were identical across conditions, comparable trust ratings are consistent with a manipulation that changed role without changing capability. \textbf{As such, H3 was not supported: persona role did not differentiate perceived trust.} Moderation analyses for pre-task AI Acceptance and Fear \cite{sindermann2021assessing}, design experience, and AI familiarity (Condition $\times$ Moderator interactions, HC3 robust standard errors, Holm correction across 16 tests) showed no significant moderation of any HCTS construct (all $p_{\mathrm{Holm}} = 1.000$).

\subsection{Behavioural Reliance and Idea Adoption (RQ3)}
\label{sec: result_reliance}
We additionally examined participants' behavioural reliance on the conversational agent by comparing each ideation note with its corresponding interaction trace. As shown in \Cref{tab:behavioural-reliance}, the 233 ideation notes were classified into five categories ranging from greater to lesser participant independence: (a) \textit{Human originated}: ideas where there was no apparent adoption from the LLM; (b) \textit{Human originated and discussed with the LLM}: ideas where there was no apparent adoption from the LLM but where the idea was discussed with the LLM; (c) \textit{Human originated with LLM refinement}: ideas that were first sourced by participants but then modified by the LLM; (d) \textit{LLM originated with human refinement}: ideas that were first sourced by the LLM and then modified by participants; and (e) \textit{Direct adoption from the LLM} : ideas that were sourced by the LLM and then adopted by participants without modification. Across all three conditions, 138 notes (59.2 \% of all notes) were contributed independently by participants, 22 (9.4 \%) were created by participants and discussed with the LLM without incorporating its content, and 15 (6.4 \%) were refined with the LLM. The remaining 58 notes (24.9 \%) sourced from the LLM: 21 (9.0 \%) were subsequently refined by participants, and 37 (15.9 \%) were adopted directly.

Specifically, ideation notes with adoption by the LLM (categories (c), (d), and (e) in \Cref{tab:behavioural-reliance}) was 32 of 69 notes in the Colleague condition (46.4 \%), 28 of 102 notes in the Bus Driver condition (27.5 \%), and 13 of 62 notes in the Baseline condition (21.0 \%). The largest proportional difference was found for direct adoption, which occurred 19 times out of 69 in the Colleague condition (27.5 \%), compared to 12 out of 102 notes in the Bus Driver condition (11.8 \%) and 6 times out of 62 notes in the Baseline condition (9.7 \%). On the contrary, human-generated ideas, consulted with the LLM but without using the contents, were more frequent in the Bus Driver condition (16/102, 15.7 \%) compared to the Colleague (5/69, 7.2 \%) and Baseline (1/62, 1.6 \%) conditions. Consequently, \textbf{the highest proportion of ideas with noticeable adoption from the LLM was found in the Colleague condition, while discussing an idea with the LLM without using its content was most frequent in the Bus Driver condition}. 

The interaction traces also illustrated how these forms of reliance emerged. A majority of the participants (total: $n$ = 21; Bus Driver: $n$ = 8; Colleague $n$ = 8; Baseline $n$ = 5) used the agent as a source of design ideas, either by adopting its suggestions directly or by developing them further. For example, participant P23 specifically asked the agent for “five design ideas about this (designing traffic signals to make driving smoother and safer)." As a result, the LLM agent (in the Bus Driver condition) suggested, among other ideas, “a simple bus-to-bus light signal for yielding, stopping, or merging" and “vibration or tone alert indicating that the other bus is slowing or pulling out." Both ideas appeared in P23’s ideation notes. These results show a direct route of ideas adoption, where the participant entrusted some of the ideation process to the LLM agent and included in their ideations. Other participants (total: $n$ = 6; Bus Driver: $n$ = 2; Colleague $n$ = 2; Baseline $n$ = 2) made interaction with the LLM to enhance their ideas. For example, P040 suggested initially “a bell at the front of the bus that kids or the driver could ring to say thank you or have a nice day." After further elaboration of this idea on the basis of the LLM, P40 noted the “front-of-bus appreciation bell or chime" that would help to create a better attitude towards others on the bus in the ideations. Moreover, more participants (total: $n$ = 11; Bus Driver: $n$ = 7; Colleague $n$ = 3; Baseline $n$ = 1) used the LLM as a perspective source without triggering initial ideation. P03 generated their own ideas about voice control, sensing and driver assistance and then asked the LLM (in the Bus Driver Condition), “what do you think about my ideas, and what else do you want to say?" We believe that the participants, rather than looking for an initial solution, leveraged the assigned persona from the LLM to evaluate the design process that had already started.

\begin{table*}[h]
\centering
\caption{Idea Provenance and Adoption across the three persona conditions. Percentage values have been computed for each condition individually. Categories are ranked from higher independence (more human initiated ideas) to lower independence (more reliance on LLM-generated content): (a) \textit{Human originated} indicates ideas which are produced independently by the participants; (b) \textit{Human originated and discussed with LLM} refers to ideas which were independently produced by participants but later reviewed with the LLM without including LLM-generated contents; (c) \textit{Human originated with LLM refinement} refers to ideas which were initially produced independently by participants but refined with the help of the LLM; (d) \textit{LLM originated with human refinement} refers to ideas initially proposed by the LLM and modified by participants; and (e) \textit{Direct adoption from LLM} refers to ideas which were proposed by the LLM and adopted directly by participants in the ideation notes.}
\label{tab:behavioural-reliance}

\begin{tabular}{clcccc}
\toprule
&
\multirow{2}{*}{\textbf{Idea Adoption}}
& \textbf{Bus Driver}
& \textbf{Colleague}
& \textbf{Baseline}
& \textbf{Overall} \\
&
& $(n=102)$ & $(n=69)$ & $(n=62)$ & $(N=233)$ \\
\midrule

\multirow[c]{5}{*}{
    \scriptsize
    \shortstack[c]{
        \textit{Higher} \\[-1pt]
        \textit{Independence} \\[-1pt]
        \rotatebox{90}{\scalebox{1.8}[1]{$\Longleftrightarrow$}} \\[-1pt]
        \textit{Lower} \\[-1pt]
        \textit{Independence}
    }
}

& (a) Human originated
& 58 (56.9\%)
& 32 (46.4\%)
& 48 (77.4\%)
& 138 (59.2\%) \\

& (b) Human originated and discussed with LLM
& 16 (15.7\%)
& 5 (7.2\%)
& 1 (1.6\%)
& 22 (9.4\%) \\

& (c) Human originated with LLM refinement
& 6 (5.9\%)
& 5 (7.2\%)
& 4 (6.5\%)
& 15 (6.4\%) \\

& (d) LLM originated with human refinement
& 10 (9.8\%)
& 8 (11.6\%)
& 3 (4.8\%)
& 21 (9.0\%) \\

& (e) Direct adoption from LLM
& 12 (11.8\%)
& 19 (27.5\%)
& 6 (9.7\%)
& 37 (15.9\%) \\

\midrule
&
\textbf{Total}
& \textbf{102 (100\%)}
& \textbf{69 (100\%)}
& \textbf{62 (100\%)}
& \textbf{233 (100\%)} \\

\bottomrule
\end{tabular}
\Description{Idea provenance for 233 ideas across the Bus Driver, Colleague, and Baseline conditions. Each entry gives the number of ideas followed by the percentage within that condition. Human-originated ideas accounted for 58 (56.9\%), 32 (46.4\%), and 48 (77.4\%) ideas, respectively. Human-originated ideas discussed with the LLM accounted for 16 (15.7\%), 5 (7.2\%), and 1 (1.6\%). Human-originated ideas refined by the LLM accounted for 6 (5.9\%), 5 (7.2\%), and 4 (6.5\%). LLM-originated ideas refined by participants accounted for 10 (9.8\%), 8 (11.6\%), and 3 (4.8\%). Directly adopted LLM ideas accounted for 12 (11.8\%), 19 (27.5\%), and 6 (9.7\%). Overall, 59.2\% of ideas were independently human-originated, while 15.9\% were directly adopted from the LLM. The Baseline condition had the highest proportion of independently produced ideas, whereas the Colleague condition had the highest proportion of direct LLM adoption.}
\end{table*}

\section{Discussion}
In this study, we examined how assigning different conversational personas to the same retrieval-grounded LLM shaped design ideation. We measured state empathy, trust, and behavioural reliance, which are important to the idea generation process. Overall, our results showed that both role-based agents (Bus Driver and Colleague) promoted ideation that was more grounded to context and resulted in positive changes in state empathy compared to the Baseline. At the same time, self-reported trust did not change between the conditions while interaction log suggested that participants adopted and developed LLM-generated ideas differently across the persona conditions. We interpret this pattern through the lens of \textit{role-based epistemic framing} \cite{hammer2000resources} introduced in the \cref{sec: introduction}. A persona role influences more than conversational style: it indicates what types of knowledge the agent is expected to provide, what questions are appropriate to ask, and how its responses fit into the ideation process. In this study, the Bus Driver persona was more focused on situational experience and operational aspects, and the Colleague persona emphasized ideation and idea improvement. These epistemic frames influenced both the ideations generated by participants and the process of interacting with the LLM.

\subsection{Role-based Personas Ground Ideation}

Participants in both the Bus Driver and Colleague persona conditions produced ideas that were more relevant and feasible than the Baseline. The only condition that differed from the Baseline regarding the general idea of specificity was the Bus Driver condition. Yet, in terms of novelty of generated ideas, there were no differences between the two role-based conditions and between the generic baseline. This means that the major influence of the role-based personas lied not in broadening of the problem space, but in better alignment of the solutions with the problem context. What is interesting is that the underlying LLM, video content, and retrieval pipeline were held constant across conditions. Participants in the role-based conditions were also not provided with additional source materials. Rather, the conversational personas shaped how the same information was interpreted and mobilized. The assumption that adopting the perspective of a stakeholder led to increased importance of facts for the design process explains why the Bus Driver persona prompted the participants to pay more attention to the issues related to the given context, such as drive routing, safety, passengers, and traffic. On the other hand, the Colleague persona may have guided participants into the creation of design specifications from the same observations. 

The observation also aligns with the theory of Computers Are Social Actors (CASA) \cite{nass1994computers}, where people tend to use known social scripts based on relatively weak social cues provided by computers. With conversational LLMs, a relevant social cue can be not only the social nature of the system but also the role the system is expected to play. For example, a domain-stakeholder persona such as “Bus Driver" may be associated with situational knowledge, whereas a professional co-designer persona such as “Colleague" may imply collaboration knowledge. Even though role-based social actors may help align ideas with the context of a problem, there is no evidence of enhanced novelty resulting from this alignment. This tendency also correlates with results obtained in prior studies. According to Shaer et al. \cite{shaer2024ai}, LLM augmentation of ideation processes helps not only generate ideas but evaluate them in collaborative contexts. However, AI-generated information can lead to design fixation and produce fewer novel ideas \cite{wadinambiarachchi2024effects}. Thus, the absence of differences in the novelty in this study can be explained in a similar way. Role-based conditioning steers people toward interpreting information that is already known rather than expanding their search space.

\subsection{Role Personas Prevent the Loss of Cognitive Empathy During the Shift to Solutions}
\label{sec:discussion-empathy}
Our findings on changes in state empathy provide another perspective on how the role-based personas grounded participants in ideation. State empathy was first measured after all participants had watched the same case video. The measurement served as a pre-task baseline to enable us to account for individual differences in empathic responses to the context case and the video's initial influence. As described in \Cref{sec: procedure}, state empathy was measured again after the ideation task, and change scores were calculated by subtracting the first measurement (T1) from the second (T2). In the Baseline condition, both the overall and cognitive state empathy declined between T1 and T2. In both role-based conditions, the state empathy increased. We interpret this to suggest that ideating with a generic agent erodes attention to the stakeholder as the designer turns to solutions, and that a role-based persona prevents this erosion by keeping the stakeholder salient. Without the socially relevant role of the personas, the stakeholders might have gradually become insignificant as the participants moved on with their ideation process. However, the roles of the "Bus Driver" and the "Colleague" kept the implications of the stakeholders prominent in the discussion. In this sense, role-based personas can be understood as \textit{perspective-taking scaffolds} that help participants maintain a connection to the stakeholder throughout ideation. Our findings also share similarities with Noel \cite{lo2025noel}, an empirical study in which interaction with an LLM persona supported children's expressions of empathy while they designed for a peer. We extend this work by comparing a domain-stakeholder persona, a professional co-designer persona, and a generic baseline under controlled conditions. Our study suggests that persona dialogue may help sustain cognitive attention to a stakeholder's situation during ideation.

To understand how the different role-based personas may have sustained the cognitive attention, we draw on Kouprie and Sleeswijk Visser's account of design empathy as a movement between "stepping into" target groups' situation and "stepping out" to translate that understanding into design action during ideation \cite{kouprie2009framework}. Building on this framing, the Bus Driver persona might support stepping into by maintaining a first-person situated perspective for the target groups in the ideation context. The Colleague persona may instead support stepping out by helping participants analytically interpret stakeholder (a bus driver) needs and translate them into design implications. At the same time, understanding personas as perspective-taking scaffolds places an important boundary: a more positive change in cognitive empathy does not establish that the LLM accurately represented the lived experience of an actual bus driver. As Bennett and Rosner indicated, having empathy can create a sense of knowing another person but also create difficulties in understanding experience, power, and embodiment \cite{bennett2019promise}. This risk might become prominent when an LLM speaks confidently in the first person, even when its responses are retrieval-grounded. Therefore, we suggest that the Bus Driver persona should be understood as \textit{reflection on a stakeholder perspective} to keep it cognitively available during ideation, rather than imitating conversations to an authentic stakeholder or replacing the participation of actual stakeholders.

\subsection{Persona Roles May Shape Reliance Despite Similar Trust Evaluations}
H3 predicted that the two personas would differentiate perceived trust and it was not supported. The following interpretation is exploratory. A similar self-reported trust in \Cref{sec:result_trust} with differences in idea provenance in \Cref{sec: result_reliance}, implies that persona roles may shape how participants \textit{use} the LLM rather than their beliefs about its trustworthiness. Ideas stemming from the Colleague persona were more often included in final ideation produced by practitioners. The Bus Driver persona was more frequently consulted about ideas that participants brought up, but with less content that it generated. We believe that this is interesting because trust and reliance operate at different levels. Trust is the expectations of the individual concerning the capabilities of the LLM agent to perform effectively despite the uncertain situation, whereas reliance concerns the situated decision to accept, reject, inspect, or act upon a particular contribution \cite{lee2004trust}. Also, these two factors are related but not interchangeable as comparable assessments of the LLM agent could result in different responses based on the kind of activity involved and the role of the system \cite{raees2026people}. In our study, the model and architecture of the underlying LLM remained the same, which may help explain why participants' ratings of competence, benevolence, and perceived risk did not differ significantly across conditions. The persona role could nevertheless affect the choice of tasks to be delegated to the agent. 

When looking at the patterns of ideas adoption, the findings can be understood from the concept of \textit{ascribed epistemic authority}. Kruglanski et al. \cite{kruglanski2005says} conceptualize epistemic authority as a metacognitive belief about the validity of a knowledge source and argue that such attributions influence information seeking and people's readiness to rely on that source in judgment and action. In our study, the persona roles may have positioned the same LLM as possessing different domains of authority. The Colleague persona may have conveyed generative authority and foster the idea production and refinement to be a legitimate part of its role. By contrast, \textit{experiential authority} refers to the epistemic legitimacy accorded to a person on the basis of knowledge grounded in lived experience. Borkman \cite{borkman1976experiential} defines experiential knowledge as knowledge derived from direct personal experience. If others acknowledge this knowledge as a legitimate foundation for understanding and explaining the phenomenon, then they can confer experiential authority on the individual possessing it \cite{voronka2016politics}. In our study, the Bus Driver identity may lead participants to perceive experiential authority to the stakeholder and position itself as a source of situated knowledge. However, because the LLM possessed no lived experience, it could not hold experiential authority in this sense. As such, we use \textit{perceived experiential authority} to describe the authority that participants may attribute through role framing instead of through the agent's possession of experiential knowledge. At the same time, the generic baseline did not include specific role as a collaborator and experiential knowledge and was left to be decided by the participants. As such, a context-grounded stakeholder persona such as a bus driver may help practitioners keep ideation aligned with the stakeholder context, whereas a design-oriented co-designer persona may more likely to facilitate immediate ideation and improvement.

\subsection{Limitations and Future Work}
\label{sec:limitations}
This study demonstrates the effect of persona framing on LLM-enabled ideation, but limitations should also be considered. First, we evaluated ideation outcomes using a single task centred on school-bus driving within urban design context. This limitation could impact the applicability of results to other areas of ideation as the usefulness of a persona depends on a designer’s previous experience and speciality. Additionally, to avoid task exhaustion and keep the experiment feasible, the duration of the ideation session was limited to 20 minutes. Thus, the detected effects may be constrained by the short time frame of ideation practice. Still, this limited scope helped us investigate whether different personas of a conversational agent with the same underlying LLM architecture could affect ideation. With these restrictions in place, our study provides some preliminary proof that specialized persona framing in LLMs is a crucial variable for interaction during context-grounded design ideation.

Second, the pre-study checks ensured that the technical validity of the system was evaluated through video-event alignment, retrieval accuracy, and reaction to unanswerable questions. While the aforementioned checks ensure the validity of the VLM and retrieval-based LLM combination, they do not guarantee that the Bus Driver persona accurately represents the variety of life experiences of school bus drivers and that the Colleague persona represents the variety of perspectives and approaches of design professionals. However, the experiment compared different personas while maintaining the invariant underlying model and considered the main manipulated interaction variable. However, comprehensively reproducing such human knowledge was not the objective in this study. Instead, our goal was to examine if persona framing with fixed base of information can have different effects in the ideation process. By using a common bounded corpus, the consistency of the information base was provided so that the observed difference could not be accounted from information sources. Under such circumstances, our findings provide evidence that different personas can make the same grounded information actionable in different ways during design ideation. Further research should examine how this effect remain in case of broad evidence bases for personas and their validation by domain stakeholders.
\section{Conclusion}
As GenAI becomes increasingly embedded in the practice of designing and delivering solutions, the impact of GenAI-augmented frameworks does not only exist in provision of information but also in the communication role act in the interaction. In recent years, the role becomes important in video-based ideation, where practitioners need to translate situated observations and professional knowledge into actionable concepts while maintaining attention to stakeholder needs. In this paper, we extended a retrieval-grounded GenAI pipeline that combines VLM-based video understanding, RAG-supported professional knowledge, and persona-conditioned conversational interaction. Through a between-subjects study, we compared a Bus Driver stakeholder persona and a co-designer Colleague persona with a generic baseline. In comparison to Baseline, both role-specific conditions produced ideas rated as more relevant and feasible than those in the Baseline condition. The Bus Driver condition also produced more specific ideas than in the other conditions. Mean changes in overall and cognitive empathy were also more positive in both role-specific conditions than in the Baseline. Overall, our findings suggest that the persona framing is a crucial design factor that impacts on how the grounded information is used for ideation. In other words, the context-specialized LLM personas may work as grounded scaffolding for perspective-taking and co-ideation.

\bibliographystyle{ACM-Reference-Format}
\bibliography{main.bib}

@incollection{jacob_design_2007,
	location = {London},
	title = {Studying what people do},
    author={Salu Ylirisku and Jacob Buur},
	isbn = {978-1-84628-961-3},
	url = {https://doi.org/10.1007/978-1-84628-961-3_3},
	pages = {36--85},
	booktitle = {Designing with video: Focusing the user-centred design process},
	publisher = {Springer London},
	year = {2007},
	doi = {10.1007/978-1-84628-961-3_2},
}

@article{jordan1995interaction,
  title={Interaction analysis: Foundations and practice},
  author={Jordan, Brigitte and Henderson, Austin},
  journal={The journal of the learning sciences},
  volume={4},
  number={1},
  pages={39--103},
  year={1995},
  publisher={Taylor \& Francis},
  doi = {10.1207/s15327809jls0401_2}
}

@article{vertelney_1989, title={Using video to prototype user interfaces}, volume={21}, DOI={10.1145/70609.70615}, number={2}, journal={ACM SIGCHI Bulletin}, author={Vertelney, Laurie}, year={1989}, pages={57–61}}

@article{simonsen1997using,
  title={Using ethnography in contextural design},
  author={Simonsen, Jesper and Kensing, Finn},
  journal={Communications of the ACM},
  volume={40},
  number={7},
  pages={82--88},
  year={1997},
  publisher={ACM New York, NY, USA},
  doi = {10.1145/256175.256190}
}

@article{sindermann2021assessing,
  title={Assessing the attitude towards artificial intelligence: Introduction of a short measure in German, Chinese, and English language},
  author={Sindermann, Cornelia and Sha, Peng and Zhou, Min and Wernicke, Jennifer and Schmitt, Helena S and Li, Mei and Sariyska, Rayna and Stavrou, Maria and Becker, Benjamin and Montag, Christian},
  journal={KI-K{\"u}nstliche intelligenz},
  volume={35},
  number={1},
  pages={109--118},
  year={2021},
  publisher={Springer}, 
  doi = {10.1007/s13218-020-00689-0}
}

@inproceedings{mackay1988video,
  title={Video Prototyping: a technique for developing hypermedia systems},
  author={Mackay, Wendy E},
  booktitle={CHI’88 Conference Companion Human Factors in Computing Systems},
  volume={5},
  pages={1--3},
  year={1988}
}

@inproceedings{buur2010ethnographic,
  title={Ethnographic video as design specs},
  author={Buur, Jacob and Fraser, Euan and Oinonen, Soila and Rolfstam, Max},
  booktitle={Proceedings of the 22nd Conference of the Computer-Human Interaction Special Interest Group of Australia on Computer-Human Interaction},
  pages={49--56},
  year={2010}, 
  doi = {10.1145/1952222.1952235}
}

@inproceedings{mackay2024videoclipper,
  title={VideoClipper: Rapid Prototyping with the "Editing-in-the-Camera" Method},
  author={Mackay, Wendy E and Battut, Alexandre and Leiva, Germ{\`a}n and Beaudouin-Lafon, Michel},
  booktitle={Proceedings of the 2024 CHI Conference on Human Factors in Computing Systems},
  pages={1--14},
  year={2024}, 
  doi = {10.1145/3613904.3642458}
}

@article{guilford_creativity_1950,
	title = {Creativity},
	volume = {5},
	issn = {1935-990X},
	doi = {10.1037/h0063487},
	pages = {444--454},
	number = {9},
	journal = {American Psychologist},
	author = {Guilford, J. P.},
	year = {1950},
	note = {Place: {US}
Publisher: American Psychological Association},
    doi = {10.1037/h0063487}
}

@article{gulati2019design,
  title={Design, development and evaluation of a human-computer trust scale},
  author={Gulati, Siddharth and Sousa, Sonia and Lamas, David},
  journal={Behaviour \& Information Technology},
  volume={38},
  number={10},
  pages={1004--1015},
  year={2019},
  publisher={Taylor \& Francis}, 
  doi = {10.1080/0144929X.2019.1656779}
}

@inproceedings{bennett2019promise,
  title={The promise of empathy: Design, disability, and knowing the "other"},
  author={Bennett, Cynthia L and Rosner, Daniela K},
  booktitle={Proceedings of the 2019 CHI conference on human factors in computing systems},
  pages={1--13},
  year={2019}, 
  doi = {10.1145/3290605.3300528}
}

@article{kruglanski2005says,
  title={Says who? Epistemic authority effects in social judgment},
  author={Kruglanski, Arie W and Raviv, Amiram and Bar-Tal, Daniel and Raviv, Alona and Sharvit, Keren and Ellis, Shmuel and Mannetti, L and others},
  journal={Advances in experimental social psychology},
  volume={37},
  number={37},
  pages={345--392},
  year={2005},
  publisher={Academic Press},
  doi = {10.1016/S0065-2601(05)37006-7}
}

@article{borkman1976experiential,
  title={Experiential knowledge: A new concept for the analysis of self-help groups},
  author={Borkman, Thomasina},
  journal={Social service review},
  volume={50},
  number={3},
  pages={445--456},
  year={1976},
  publisher={University of Chicago Press}, 
  doi = {10.1086/643401}
}

@article{voronka2016politics,
  title={The politics of 'people with lived experience': Experiential authority and the risks of strategic essentialism},
  author={Voronka, Jijian},
  journal={Philosophy, Psychiatry, \& Psychology},
  volume={23},
  number={3},
  pages={189--201},
  year={2016},
  publisher={Johns Hopkins University Press}, 
  doi = {10.1353/ppp.2016.0017}
}

@inproceedings{raees2026people,
  title={Do People Appropriately Rely on AI-Advice? An Analytical Review of HCI Research on Human-AI Decision-Making},
  author={Raees, Muhammad and Khan, Vassilis-Javed and Lykourentzou, Ioanna and Papangelis, Konstantinos},
  booktitle={Proceedings of the 2026 CHI Conference on Human Factors in Computing Systems},
  pages={1--24},
  year={2026}, 
  doi = {10.1145/3772318.3791467}
}

@inproceedings{lo2025noel,
  title={Noel: A Chatbot Persona to Support Children Designing for Others},
  author={Lo, Priscilla Y and Veldhuis, Annemiek and Antle, Alissa N and DiPaola, Steve},
  booktitle={Proceedings of the 2025 CHI Conference on Human Factors in Computing Systems},
  pages={1--25},
  year={2025}, 
  doi = {10.1145/3706598.3713836}
}

@inproceedings{nass1994computers,
  title={Computers are social actors},
  author={Nass, Clifford and Steuer, Jonathan and Tauber, Ellen R},
  booktitle={Proceedings of the SIGCHI conference on Human factors in computing systems},
  pages={72--78},
  year={1994}, 
  doi = {10.1145/191666.191703}
}

@article{hammer2000resources,
  title={Resources, framing, and transfer},
  author={Hammer, David and Elby, Andrew and Scherr, Rachel E and Redish, Edward F},
  year={2000}, 
  doi = {10.1108/978-1-60752-673-520251004}, 
  journal = {Transfer of Learning from a Modern Multidisciplinary Perspective}
}

@inproceedings{madsen2000measuring,
  title={Measuring human-computer trust},
  author={Madsen, Maria and Gregor, Shirley},
  booktitle={11th australasian conference on information systems},
  volume={53},
  pages={6--8},
  year={2000},
  organization={Citeseer}
}

@article{lee2004trust,
  title={Trust in automation: Designing for appropriate reliance},
  author={Lee, John D and See, Katrina A},
  journal={Human factors},
  volume={46},
  number={1},
  pages={50--80},
  year={2004},
  publisher={SAGE Publications Sage UK: London, England}, 
  doi = {10.1518/hfes.46.1.50_30392}
}

@article{meier2021video,
  title={Video analysis and ethnographic knowledge: An empirical study of video analysis practices},
  author={Meier zu Verl, Christian and Tuma, Ren{\'e}},
  journal={Journal of Contemporary Ethnography},
  volume={50},
  number={1},
  pages={120--144},
  year={2021},
  publisher={SAGE Publications Sage CA: Los Angeles, CA}, 
  doi = {10.1177/0891241620973716}
}

@inproceedings{shaer2024ai,
  title={AI-Augmented Brainwriting: Investigating the use of LLMs in group ideation},
  author={Shaer, Orit and Cooper, Angelora and Mokryn, Osnat and Kun, Andrew L and Ben Shoshan, Hagit},
  booktitle={Proceedings of the 2024 CHI Conference on Human Factors in Computing Systems},
  pages={1--17},
  year={2024}, 
  doi = {10.1145/3613904.3642414}
}

@article{zhang2024vision,
  title={Vision-language models for vision tasks: A survey},
  author={Zhang, Jingyi and Huang, Jiaxing and Jin, Sheng and Lu, Shijian},
  journal={IEEE transactions on pattern analysis and machine intelligence},
  volume={46},
  number={8},
  pages={5625--5644},
  year={2024},
  publisher={IEEE}, 
  doi     = {10.1109/TPAMI.2024.3369699}
}

@inproceedings{he2025designminds,
  title={DesignMinds: Enhancing Video-Based Design Ideation with a Vision-Language Model and a Context-Injected Large Language Model},
  author={He, Tianhao and Stankovi{\'c}, Andrija and Niforatos, Evangelos and Kortuem, Gerd},
  booktitle={Proceedings of the 7th ACM Conference on Conversational User Interfaces},
  pages={1--15},
  year={2025}, 
  doi = {10.1145/3719160.3736633}
}

@article{zhang2023video,
  title={Video-llama: An instruction-tuned audio-visual language model for video understanding},
  author={Zhang, Hang and Li, Xin and Bing, Lidong},
  journal={arXiv preprint arXiv:2306.02858},
  year={2023}, 
  doi = {10.18653/v1/2023.emnlp-demo.49}
}

@article{boaz2018engage,
  title={How to engage stakeholders in research: design principles to support improvement},
  author={Boaz, Annette and Hanney, Stephen and Borst, Robert and O’Shea, Alison and Kok, Maarten},
  journal={Health research policy and systems},
  volume={16},
  number={1},
  pages={60},
  year={2018},
  publisher={Springer}, 
  doi = {10.1186/s12961-018-0337-6}
}

@article{sanders2008co,
  title={Co-creation and the new landscapes of design},
  author={Sanders, Elizabeth B-N and Stappers, Pieter Jan},
  journal={Co-design},
  volume={4},
  number={1},
  pages={5--18},
  year={2008},
  publisher={Taylor \& Francis}, 
  doi = {10.1080/15710880701875068}
}

@article{abras2004user,
  title={User-centered design},
  author={Abras, Chadia and Maloney-Krichmar, Diane and Preece, Jenny and others},
  journal={Bainbridge, W. Encyclopedia of Human-Computer Interaction. Thousand Oaks: Sage Publications},
  volume={37},
  number={4},
  pages={445--456},
  year={2004}
}

@article{brysch2024process,
  title={The process of value setting through co-design: the case of La Borda, Barcelona},
  author={Brysch, Sara Lia and Garcia i Mateu, Adri{\`a} and Czischke, Darinka},
  journal={CoDesign},
  volume={20},
  number={3},
  pages={405--421},
  year={2024},
  publisher={Taylor \& Francis}, 
  doi = {10.1080/15710882.2023.2277724}
}

@inproceedings{goodman2011understanding,
  title={Understanding interaction design practices},
  author={Goodman, Elizabeth and Stolterman, Erik and Wakkary, Ron},
  booktitle={Proceedings of the SIGCHI conference on human factors in computing systems},
  pages={1061--1070},
  year={2011}, 
  doi = {10.1145/1978942.1979100}
}

@article{steen2011benefits,
  title={Benefits of co-design in service design projects},
  author={Steen, Marc and Manschot, Menno and De Koning, Nicole},
  journal={International journal of design},
  volume={5},
  number={2},
  year={2011},
  publisher={Chinese Institute of Design}
}

@article{kleinsmann2008barriers,
  title={Barriers and enablers for creating shared understanding in co-design projects},
  author={Kleinsmann, Maaike and Valkenburg, Rianne},
  journal={Design studies},
  volume={29},
  number={4},
  pages={369--386},
  year={2008},
  publisher={Elsevier}, 
  doi = {10.1016/j.destud.2008.03.003}
}

@inproceedings{tomico2011designers,
  title={Designers and Stakeholders Defining Design Opportunities "In-Situ" through Co-reflection},
  author={Tomico, Oscar and Garcia, Iolanda},
  booktitle={conference; Participatory Innovation Conference-PINC 2011; 2011-01-13; 2011-01-15},
  pages={58--64},
  year={2011},
  organization={University of Southern Denmark}
}

@article{mitchell2016empirical,
  title={Empirical investigation of the impact of using co-design methods when generating proposals for sustainable travel solutions},
  author={Mitchell, Val and Ross, Tracy and May, Andrew and Sims, Ruth and Parker, Christopher},
  journal={CoDesign},
  volume={12},
  number={4},
  pages={205--220},
  year={2016},
  publisher={Taylor \& Francis}, 
  doi = {10.1080/15710882.2015.1091894}
}

@article{antonini2021overview,
  title={An overview of co-design: advantages, challenges and perspectives of users’ involvement in the design process},
  author={Antonini, Matteo},
  journal={Journal of Design Thinking},
  volume={2},
  number={1},
  pages={45--60},
  year={2021},
  doi = {10.22059/jdt.2020.272513.1018},
  publisher={University of Tehran-Kish International Campus}
}

@article{cockbill2019assessment,
  title={The assessment of meaningful outcomes from co-design: a case study from the energy sector},
  author={Cockbill, Stuart A and May, Andrew and Mitchell, Val},
  journal={She Ji: The Journal of Design, Economics, and Innovation},
  volume={5},
  number={3},
  pages={188--208},
  year={2019},
  publisher={Elsevier}, 
  doi = {10.1016/j.sheji.2019.07.004}
}

@article{trischler2018value,
  title={The value of codesign: The effect of customer involvement in service design teams},
  author={Trischler, Jakob and Pervan, Simon J and Kelly, Stephen J and Scott, Don R},
  journal={Journal of Service Research},
  volume={21},
  number={1},
  pages={75--100},
  year={2018},
  publisher={Sage Publications Sage CA: Los Angeles, CA}, 
  doi = {10.1177/1094670517714060}
}

@inproceedings{NEURIPS2023_9a6a435e,
 author = {Dai, Wenliang and Li, Junnan and LI, DONGXU and Tiong, Anthony and Zhao, Junqi and Wang, Weisheng and Li, Boyang and Fung, Pascale N and Hoi, Steven},
 booktitle = {Advances in Neural Information Processing Systems},
 editor = {A. Oh and T. Naumann and A. Globerson and K. Saenko and M. Hardt and S. Levine},
 pages = {49250--49267},
 publisher = {Curran Associates, Inc.},
 title = {InstructBLIP: Towards General-purpose Vision-Language Models with Instruction Tuning},
 url = {https://proceedings.neurips.cc/paper_files/paper/2023/file/9a6a435e75419a836fe47ab6793623e6-Paper-Conference.pdf},
 volume = {36},
 year = {2023}, 
 doi = {10.48550/arXiv.2305.06500}
}

@article{chandrasegaran2025synthetic, title={Synthetic users: insights from designers’ interactions with persona-based chatbots}, volume={39}, DOI={10.1017/S0890060424000283}, journal={Artificial Intelligence for Engineering Design, Analysis and Manufacturing}, author={Gu, (Eric) Heng and Chandrasegaran, Senthil and Lloyd, Peter}, year={2025}, pages={e2}}

@inproceedings{shin2024understanding,
  title={Understanding human-AI workflows for generating personas},
  author={Shin, Joongi and Hedderich, Michael A and Rey, Bart{\l}omiej Jakub and Lucero, Andr{\'e}s and Oulasvirta, Antti},
  booktitle={Proceedings of the 2024 ACM designing interactive systems conference},
  pages={757--781},
  year={2024}, 
  doi = {10.1145/3643834.3660729}
}

@article{de2025user,
  title={User Personas, Ideation and Large Language Models: A Post-Hoc Study},
  author={De Paoli, Stefano},
  journal={International Journal of Human-Computer Studies},
  pages={103690},
  year={2025},
  publisher={Elsevier}, 
  doi = {10.1016/j.ijhcs.2025.103690}
}

@article{liu2024personaflow,
  title={Personaflow: Boosting research ideation with llm-simulated expert personas},
  author={Liu, Yiren and Sharma, Pranav and Oswal, Mehul Jitendra and Xia, Haijun and Huang, Yun},
  journal={arXiv preprint arXiv:2409.12538},
  year={2024}, 
  doi = {10.1145/3715336.3735789}
}

@article{dorst2001creativity,
  title={Creativity in the design process: co-evolution of problem--solution},
  author={Dorst, Kees and Cross, Nigel},
  journal={Design studies},
  volume={22},
  number={5},
  pages={425--437},
  year={2001},
  publisher={Elsevier}, 
  dio = {10.1016/S0142-694X(01)00009-6}
}

@article{gonccalves2021life,
  title={The life cycle of creative ideas: Towards a dual-process theory of ideation},
  author={Gon{\c{c}}alves, Milene and Cash, Philip},
  journal={Design Studies},
  volume={72},
  pages={100988},
  year={2021},
  publisher={Elsevier}
}

@book{ylirisku2007designing,
  title={Designing with Video: Focusing the user-centred design process},
  author={Ylirisku, Salu and Buur, Jacob},
  year={2007},
  publisher={Springer}
}

@inproceedings{mackay1999video,
  title={Video brainstorming and prototyping: techniques for participatory design},
  author={Mackay, Wendy E and Fayard, Anne Laure},
  booktitle={CHI'99 extended abstracts on Human factors in computing systems},
  pages={118--119},
  year={1999}
}

@article{tatar1989using,
  title={Using video-based observation to shape the design of a new technology},
  author={Tatar, Deborah},
  journal={ACM SIGCHI Bulletin},
  volume={21},
  number={2},
  pages={108--111},
  year={1989},
  publisher={ACM New York, NY, USA}
}

@inproceedings{buur2000video,
  title={Video card game: an augmented environment for user centred design discussions},
  author={Buur, Jacob and Soendergaard, Astrid},
  booktitle={Proceedings of DARE 2000 on Designing augmented reality environments},
  pages={63--69},
  year={2000}
}

@inproceedings{yuan2022wordcraft,
  title={Wordcraft: story writing with large language models},
  author={Yuan, Ann and Coenen, Andy and Reif, Emily and Ippolito, Daphne},
  booktitle={Proceedings of the 27th International Conference on Intelligent User Interfaces},
  pages={841--852},
  year={2022}
}

@inproceedings{chung2022talebrush,
  title={TaleBrush: Sketching stories with generative pretrained language models},
  author={Chung, John Joon Young and Kim, Wooseok and Yoo, Kang Min and Lee, Hwaran and Adar, Eytan and Chang, Minsuk},
  booktitle={Proceedings of the 2022 CHI Conference on Human Factors in Computing Systems},
  pages={1--19},
  year={2022}
}

@inproceedings{gero2023social,
  title={Social dynamics of AI support in creative writing},
  author={Gero, Katy Ilonka and Long, Tao and Chilton, Lydia B},
  booktitle={Proceedings of the 2023 CHI conference on human factors in computing systems},
  pages={1--15},
  year={2023}
}

@inproceedings{dhillon2024shaping,
  title={Shaping human-AI collaboration: Varied scaffolding levels in co-writing with language models},
  author={Dhillon, Paramveer S and Molaei, Somayeh and Li, Jiaqi and Golub, Maximilian and Zheng, Shaochun and Robert, Lionel Peter},
  booktitle={Proceedings of the 2024 CHI Conference on Human Factors in Computing Systems},
  pages={1--18},
  year={2024}
}

@inproceedings{he2025great,
  title={"A Great Start, But...": Evaluating LLM-Generated Mind Maps for Information Mapping in Video-Based Design},
  author={He, Tianhao and Saravanan, Karthi and Niforatos, Evangelos and Kortuem, Gerd},
  booktitle={Proceedings of the Extended Abstracts of the CHI Conference on Human Factors in Computing Systems},
  pages={1--7},
  year={2025}
}

@article{muller2003participatory,
  title={Participatory design: the third space in HCI. Handbook of HCI},
  author={Muller, Michael J},
  journal={Mahway NJ USA: Erlbaum},
  year={2003}
}

@book{schuler1993participatory,
  title={Participatory design: Principles and practices},
  author={Schuler, Douglas and Namioka, Aki},
  year={1993},
  publisher={CRC press}
}

@article{steen2013co,
  title={Co-design as a process of joint inquiry and imagination},
  author={Steen, Marc},
  journal={Design issues},
  volume={29},
  number={2},
  pages={16--28},
  year={2013},
  publisher={MIT Press One Rogers Street, Cambridge, MA 02142-1209, USA journals-info~…}
}

@inproceedings{hansen2019participatory,
  title={How participatory design works: mechanisms and effects},
  author={Hansen, Nicolai Brodersen and Dindler, Christian and Halskov, Kim and Iversen, Ole Sejer and Bossen, Claus and Basballe, Ditte Amund and Schouten, Ben},
  booktitle={Proceedings of the 31st Australian conference on human-computer-interaction},
  pages={30--41},
  year={2019}
}

@article{botero2020getting,
  title={Getting participatory design done: From methods and choices to translation work across constituent domains},
  author={Botero, Andrea and Hyysalo, Sampsa and Kohtala, Cindy and Whalen, Jack},
  journal={International Journal of Design},
  volume={14},
  number={2},
  pages={17--34},
  year={2020}
}

@article{elsayed2023exploring,
  title={Exploring challenges to inclusion in participatory design from the perspectives of global north practitioners},
  author={Elsayed-Ali, Salma and Bonsignore, Elizabeth and Chan, Joel},
  journal={Proceedings of the ACM on Human-Computer Interaction},
  volume={7},
  number={CSCW1},
  pages={1--25},
  year={2023},
  publisher={ACM New York, NY, USA}
}

@inproceedings{spiel2018micro,
  title={Micro-ethics for participatory design with marginalised children},
  author={Spiel, Katta and Brul{\'e}, Emeline and Frauenberger, Christopher and Bailly, Gilles and Fitzpatrick, Geraldine},
  booktitle={Proceedings of the 15th Participatory Design Conference: Full Papers-Volume 1},
  pages={1--12},
  year={2018}
}

@inproceedings{walsh2012disco,
  title={DisCo: a co-design online tool for asynchronous distributed child and adult design partners},
  author={Walsh, Greg and Druin, Allison and Guha, Mona Leigh and Bonsignore, Elizabeth and Foss, Elizabeth and Yip, Jason C and Golub, Evan and Clegg, Tamara and Brown, Quincy and Brewer, Robin and others},
  booktitle={Proceedings of the 11th International Conference on Interaction Design and Children},
  pages={11--19},
  year={2012}
}

@inproceedings{choi2025proxona,
  title={Proxona: Supporting Creators' Sensemaking and Ideation with LLM-Powered Audience Personas},
  author={Choi, Yoonseo and Kang, Eun Jeong and Choi, Seulgi and Lee, Min Kyung and Kim, Juho},
  booktitle={Proceedings of the 2025 CHI Conference on Human Factors in Computing Systems},
  pages={1--32},
  year={2025}
}

@inproceedings{vines2013configuring,
  title={Configuring participation: on how we involve people in design},
  author={Vines, John and Clarke, Rachel and Wright, Peter and McCarthy, John and Olivier, Patrick},
  booktitle={Proceedings of the SIGCHI conference on human factors in computing systems},
  pages={429--438},
  year={2013}
}

@inproceedings{ma2015exiting,
  title={Exiting the design studio: Leveraging online participants for early-stage design feedback},
  author={Ma, Xiaojuan and Yu, Li and Forlizzi, Jodi L and Dow, Steven P},
  booktitle={Proceedings of the 18th ACM Conference on Computer Supported Cooperative Work \& Social Computing},
  pages={676--685},
  year={2015}
}

@inproceedings{park2022social,
  title={Social simulacra: Creating populated prototypes for social computing systems},
  author={Park, Joon Sung and Popowski, Lindsay and Cai, Carrie and Morris, Meredith Ringel and Liang, Percy and Bernstein, Michael S},
  booktitle={Proceedings of the 35th Annual ACM Symposium on User Interface Software and Technology},
  pages={1--18},
  year={2022}
}

@article{parasuraman1997humans,
  title={Humans and automation: Use, misuse, disuse, abuse},
  author={Parasuraman, Raja and Riley, Victor},
  journal={Human factors},
  volume={39},
  number={2},
  pages={230--253},
  year={1997},
  publisher={SAGE Publications Sage CA: Los Angeles, CA}
}

@inproceedings{jakesch2023co,
  title={Co-writing with opinionated language models affects users’ views},
  author={Jakesch, Maurice and Bhat, Advait and Buschek, Daniel and Zalmanson, Lior and Naaman, Mor},
  booktitle={Proceedings of the 2023 CHI conference on human factors in computing systems},
  pages={1--15},
  year={2023}
}

@book{amabile2011componential,
  title={Componential theory of creativity},
  author={Amabile, Teresa},
  year={2011},
  publisher={Harvard Business School Boston, MA}
}

@article{ryan2000self,
  title={Self-determination theory and the facilitation of intrinsic motivation, social development, and well-being.},
  author={Ryan, Richard M and Deci, Edward L},
  journal={American psychologist},
  volume={55},
  number={1},
  pages={68},
  year={2000},
  publisher={American Psychological Association}
}

@article{edmondson1999psychological,
  title={Psychological safety and learning behavior in work teams},
  author={Edmondson, Amy},
  journal={Administrative science quarterly},
  volume={44},
  number={2},
  pages={350--383},
  year={1999},
  publisher={Sage Publications}
}

@inproceedings{oh2018lead,
  title={I lead, you help but only with enough details: Understanding user experience of co-creation with artificial intelligence},
  author={Oh, Changhoon and Song, Jungwoo and Choi, Jinhan and Kim, Seonghyeon and Lee, Sungwoo and Suh, Bongwon},
  booktitle={Proceedings of the 2018 CHI conference on human factors in computing systems},
  pages={1--13},
  year={2018}
}

@inproceedings{pan2026ufvideo,
  title={Ufvideo: Towards unified fine-grained video cooperative understanding with large language models},
  author={Pan, Hewen and Wei, Cong and Liang, Dashuang and Huang, Zepeng and Gao, Pengfei and Zhou, Ziqi and Xue, Lulu and Yan, Pengfei and Wei, Xiaoming and Li, Minghui and others},
  booktitle={Proceedings of the IEEE/CVF Conference on Computer Vision and Pattern Recognition},
  pages={31833--31844},
  year={2026}
}

@article{dietvorst2015algorithm,
  title={Algorithm aversion: people erroneously avoid algorithms after seeing them err.},
  author={Dietvorst, Berkeley J and Simmons, Joseph P and Massey, Cade},
  journal={Journal of experimental psychology: General},
  volume={144},
  number={1},
  pages={114},
  year={2015},
  publisher={American Psychological Association}
}

@inproceedings{caba2015activitynet,
  title={Activitynet: A large-scale video benchmark for human activity understanding},
  author={Caba Heilbron, Fabian and Escorcia, Victor and Ghanem, Bernard and Carlos Niebles, Juan},
  booktitle={Proceedings of the ieee conference on computer vision and pattern recognition},
  pages={961--970},
  year={2015}
}

@article{zhang2019bertscore,
  title={Bertscore: Evaluating text generation with bert},
  author={Zhang, Tianyi and Kishore, Varsha and Wu, Felix and Weinberger, Kilian Q and Artzi, Yoav},
  journal={arXiv preprint arXiv:1904.09675},
  year={2019}
}

@article{lewis2020retrieval,
  title={Retrieval-augmented generation for knowledge-intensive nlp tasks},
  author={Lewis, Patrick and Perez, Ethan and Piktus, Aleksandra and Petroni, Fabio and Karpukhin, Vladimir and Goyal, Naman and K{\"u}ttler, Heinrich and Lewis, Mike and Yih, Wen-tau and Rockt{\"a}schel, Tim and others},
  journal={Advances in neural information processing systems},
  volume={33},
  pages={9459--9474},
  year={2020}
}

@inproceedings{wadinambiarachchi2024effects,
  title={The effects of generative AI on design fixation and divergent thinking},
  author={Wadinambiarachchi, Samangi and Kelly, Ryan M and Pareek, Saumya and Zhou, Qiushi and Velloso, Eduardo},
  booktitle={Proceedings of the 2024 CHI conference on human factors in computing systems},
  pages={1--18},
  year={2024}
}

@incollection{sanders2002user,
  title={From user-centered to participatory design approaches},
  author={Sanders, Elizabeth B-N},
  booktitle={Design and the social sciences},
  pages={18--25},
  year={2002},
  publisher={CRC Press}
}

@article{chen2023understanding,
  title={Understanding the role of human intuition on reliance in human-AI decision-making with explanations},
  author={Chen, Valerie and Liao, Q Vera and Wortman Vaughan, Jennifer and Bansal, Gagan},
  journal={Proceedings of the ACM on Human-computer Interaction},
  volume={7},
  number={CSCW2},
  pages={1--32},
  year={2023},
  publisher={ACM New York, NY, USA}
}

@inproceedings{ha2024clochat,
  title={CloChat: Understanding how people customize, interact, and experience personas in large language models},
  author={Ha, Juhye and Jeon, Hyeon and Han, Daeun and Seo, Jinwook and Oh, Changhoon},
  booktitle={Proceedings of the 2024 CHI conference on human factors in computing systems},
  pages={1--24},
  year={2024}
}

@article{fok2024search,
  title={In search of verifiability: Explanations rarely enable complementary performance in AI-advised decision making},
  author={Fok, Raymond and Weld, Daniel S},
  journal={AI Magazine},
  volume={45},
  number={3},
  pages={317--332},
  year={2024},
  publisher={Wiley Online Library}
}

@inproceedings{metzger2024empowering,
  title={Empowering calibrated (dis-) trust in conversational agents: A user study on the persuasive power of limitation disclaimers vs. authoritative style},
  author={Metzger, Luise and Miller, Linda and Baumann, Martin and Kraus, Johannes},
  booktitle={Proceedings of the 2024 CHI Conference on Human Factors in Computing Systems},
  pages={1--19},
  year={2024}
}

@inproceedings{cohn2024believing,
  title={Believing anthropomorphism: Examining the role of anthropomorphic cues on trust in large language models},
  author={Cohn, Michelle and Pushkarna, Mahima and Olanubi, Gbolahan O and Moran, Joseph M and Padgett, Daniel and Mengesha, Zion and Heldreth, Courtney},
  booktitle={Extended Abstracts of the CHI Conference on Human Factors in Computing Systems},
  pages={1--15},
  year={2024}
}

@article{manual2005commercial,
  title={Commercial Driver License Manual},
  author={Manual, CDL Driver’s},
  journal={New Jersey Motor Vehicle Commission},
  year={2005}
}

@techreport{campbell2016human,
title        = {Human Factors Design Guidance for Driver-Vehicle Interfaces},
author       = {Campbell, J. L. and Brown, J. L. and Graving, J. S. and Richard, C. M. and Lichty, M. G. and Sanquist, T. and Morgan, J. L.},
year         = {2016},
month        = dec,
institution  = {National Highway Traffic Safety Administration},
address      = {Washington, DC},
number       = {DOT HS 812 360}
}

@article{hu2021dual,
  title={Dual humanness and trust in conversational AI: A person-centered approach},
  author={Hu, Peng and Lu, Yaobin and others},
  journal={Computers in Human Behavior},
  volume={119},
  pages={106727},
  year={2021},
  publisher={Elsevier}
}

@inproceedings{qi2024long2rag,
  title={Long2rag: Evaluating long-context \& long-form retrieval-augmented generation with key point recall},
  author={Qi, Zehan and Xu, Rongwu and Guo, Zhijiang and Wang, Cunxiang and Zhang, Hao and Xu, Wei},
  booktitle={Findings of the Association for Computational Linguistics: EMNLP 2024},
  pages={4852--4872},
  year={2024}
}

@article{huang2025survey,
  title={A survey on hallucination in large language models: Principles, taxonomy, challenges, and open questions},
  author={Huang, Lei and Yu, Weijiang and Ma, Weitao and Zhong, Weihong and Feng, Zhangyin and Wang, Haotian and Chen, Qianglong and Peng, Weihua and Feng, Xiaocheng and Qin, Bing and others},
  journal={ACM Transactions on Information Systems},
  volume={43},
  number={2},
  pages={1--55},
  year={2025},
  publisher={ACM New York, NY}
}

@article{shen2010scale,
  title={On a scale of state empathy during message processing},
  author={Shen, Lijiang},
  journal={Western Journal of Communication},
  volume={74},
  number={5},
  pages={504--524},
  year={2010},
  publisher={Taylor \& Francis}
}

@book{lazarus1991emotion,
  title={Emotion and adaptation},
  author={Lazarus, Richard S},
  year={1991},
  publisher={Oxford University Press}
}

@article{valacich1995effects,
  title={The effects of numerical and logical group size on computer-mediated idea generation},
  author={Valacich, Joseph S and Wheeler, Bradley C and Mennecke, Brian E and Wachter, Renee},
  journal={Organizational Behavior and Human Decision Processes},
  volume={62},
  number={3},
  pages={318--329},
  year={1995},
  publisher={Elsevier}
}

@article{eisenberger2001incremental,
  title={Incremental effects of reward on creativity.},
  author={Eisenberger, Robert and Rhoades, Linda},
  journal={Journal of personality and social psychology},
  volume={81},
  number={4},
  pages={728},
  year={2001},
  publisher={American Psychological Association}
}

@article{besemer1981analysis,
  title={Analysis of creative products: review and synthesis.},
  author={Besemer, Susan P and Treffinger, Donald J},
  journal={The Journal of Creative Behavior},
  year={1981},
  publisher={Creative Education Foundation}
}

@article{durand1992creativity,
  title={Creativity software and DSS: Cautionary findings},
  author={Durand, Douglas E and VanHuss, Susie H},
  journal={Information \& management},
  volume={23},
  number={1},
  pages={1--6},
  year={1992},
  publisher={Elsevier}
}

@article{cady1999team,
  title={Team innovation and perceptions of consideration: What difference does diversity make?},
  author={Cady, Steven H and Valentine, Joanie},
  journal={Small group research},
  volume={30},
  number={6},
  pages={730--750},
  year={1999},
  publisher={Sage Publications Sage CA: Thousand Oaks, CA}
}

@article{runco1993judgments,
  title={Judgments of originality and appropriateness as predictors of creativity},
  author={Runco, Mark A and Charles, Robyn E},
  journal={Personality and individual differences},
  volume={15},
  number={5},
  pages={537--546},
  year={1993},
  publisher={Elsevier}
}

@article{kramer1997impact,
  title={The impact of brainstorming techniques on subsequent group processes: Beyond generating ideas},
  author={Kramer, Michael W and Kuo, Chao Lan and Dailey, John C},
  journal={Small group research},
  volume={28},
  number={2},
  pages={218--242},
  year={1997},
  publisher={SAGE PUBLICATIONS, INC. 2455 Teller Road, Thousand Oaks, CA 91320}
}

@article{cooper1998some,
  title={Some liberating effects of anonymous electronic brainstorming},
  author={Cooper, William H and Gallupe, R Brent and Pollard, Sandra and Cadsby, Jana},
  journal={Small group research},
  volume={29},
  number={2},
  pages={147--178},
  year={1998},
  publisher={Sage Publications Sage CA: Thousand Oaks, CA}
}

@book{kirton1989adaptors,
  title={Adaptors and Innovators: Styles of Creativity and Problem-solving},
  author={Kirton, M.J.},
  isbn={9780415024242},
  lccn={88025196},
  year={1989},
  publisher={Routledge}
}

@article{redmond1993putting,
  title={Putting creativity to work: Effects of leader behavior on subordinate creativity},
  author={Redmond, Matthew R and Mumford, Michael D and Teach, Richard},
  journal={Organizational behavior and human decision processes},
  volume={55},
  number={1},
  pages={120--151},
  year={1993},
  publisher={Elsevier}
}

@article{maccrimmon1994stimulating,
  title={Stimulating ideas through creative software},
  author={MacCrimmon, Kenneth R and Wagner, Christian},
  journal={Management science},
  volume={40},
  number={11},
  pages={1514--1532},
  year={1994},
  publisher={INFORMS}
}

@article{decety2004functional,
  title={The functional architecture of human empathy},
  author={Decety, Jean and Jackson, Philip L},
  journal={Behavioral and cognitive neuroscience reviews},
  volume={3},
  number={2},
  pages={71--100},
  year={2004},
  publisher={Sage Publications Sage CA: Thousand Oaks, CA}
}

@article{preston2002empathy,
  title={Empathy: Its ultimate and proximate bases},
  author={Preston, Stephanie D and De Waal, Frans BM},
  journal={Behavioral and brain sciences},
  volume={25},
  number={1},
  pages={1--20},
  year={2002},
  publisher={Cambridge University Press}
}

@article{mehrabian1972measure,
  title={A measure of emotional empathy.},
  author={Mehrabian, Albert and Epstein, Norman},
  journal={Journal of personality},
  year={1972},
  publisher={Blackwell Publishing}
}

@inproceedings{fast2016empath,
  title={Empath: Understanding topic signals in large-scale text},
  author={Fast, Ethan and Chen, Binbin and Bernstein, Michael S},
  booktitle={Proceedings of the 2016 CHI conference on human factors in computing systems},
  pages={4647--4657},
  year={2016}
}

@inproceedings{maaz2024video,
  title={Video-chatgpt: Towards detailed video understanding via large vision and language models},
  author={Maaz, Muhammad and Rasheed, Hanoona and Khan, Salman and Khan, Fahad},
  booktitle={Proceedings of the 62nd Annual Meeting of the Association for Computational Linguistics (Volume 1: Long Papers)},
  pages={12585--12602},
  year={2024}
}

@article{guilford1967creativity,
  title={Creativity: Yesterday, today and tomorrow},
  author={Guilford, Joy P},
  journal={The Journal of Creative Behavior},
  volume={1},
  number={1},
  pages={3--14},
  year={1967},
  publisher={Wiley Online Library}
}

@article{guilford1957creative,
  title={Creative abilities in the arts.},
  author={Guilford, Joy P},
  journal={Psychological review},
  volume={64},
  number={2},
  pages={110},
  year={1957},
  publisher={American Psychological Association}
}

@article{dean2006identifying,
  title={Identifying good ideas: constructs and scales for idea evaluation},
  author={Dean, Douglas L and Hender, Jill and Rodgers, Tom and Santanen, Eric},
  journal={Journal of Association for Information Systems},
  volume={7},
  number={10},
  pages={646--699},
  year={2006}
}

@article{jansson1991design,
  title={Design fixation},
  author={Jansson, David G and Smith, Steven M},
  journal={Design studies},
  volume={12},
  number={1},
  pages={3--11},
  year={1991},
  publisher={Elsevier}
}

@article{shah2003automatic,
  title={Automatic for the people: how representations of significant others implicitly affect goal pursuit.},
  author={Shah, James},
  journal={Journal of personality and social psychology},
  volume={84},
  number={4},
  pages={661},
  year={2003},
  publisher={American Psychological Association}
}

@article{kouprie2009framework,
  title={A framework for empathy in design: stepping into and out of the user's life},
  author={Kouprie, Merlijn and Visser, Froukje Sleeswijk},
  journal={Journal of Engineering Design},
  volume={20},
  number={5},
  pages={437--448},
  year={2009},
  publisher={Taylor \& Francis}
}

@inproceedings{visser2008stimulating,
  title={Stimulating empathy in ideation workshops.},
  author={Visser, Froukje Sleeswijk and Kouprie, Merlijn},
  booktitle={PDC},
  pages={174--177},
  year={2008}
}

@article{postma2012challenges,
  title={Challenges of doing empathic design: Experiences from industry},
  author={Postma, Carolien E and Zwartkruis-Pelgrim, Elly and Daemen, Elke and Du, Jia},
  journal={International journal of design},
  volume={6},
  number={1},
  year={2012},
  publisher={Chinese Institute of Design}
}

@article{leonard1997spark,
  title={Spark innovation through empathic design},
  author={Leonard, Dorothy and Rayport, Jeffrey F and others},
  journal={Harvard business review},
  volume={75},
  pages={102--115},
  year={1997}
}

@article{wacnik2025participatory,
  title={Participatory design: a systematic review and insights for future practice},
  author={Wacnik, Peter and Daly, Shanna R and Verma, Aditi},
  journal={Design Science},
  volume={11},
  pages={e21},
  year={2025},
  publisher={Cambridge University Press}
}

@article{vink2018integrating,
  title={Integrating empathy and lived experience through co-creation in service design},
  author={Vink, Josina and Oertzen, Anna-Sophie},
  year={2018}
}

@article{rheu2021systematic,
  title={Systematic review: Trust-building factors and implications for conversational agent design},
  author={Rheu, Minjin and Shin, Ji Youn and Peng, Wei and Huh-Yoo, Jina},
  journal={International Journal of Human--Computer Interaction},
  volume={37},
  number={1},
  pages={81--96},
  year={2021},
  publisher={Taylor \& Francis}
}

\appendix

\section{LLM Persona Cards}
\label{sec:persona_card}
The three persona cards below use the same layout to show the condition-specific text presented in the interface in \Cref{fig:study_interface}. Each condition also displayed a condition-specific profile image shown in \Cref{fig:persona_pipeline}.
\par\medskip
\noindent\fbox{%
\begin{minipage}{\dimexpr\linewidth-2\fboxsep-2\fboxrule\relax}
\textbf{Bus Driver Condition}\\[2pt]
\textit{Name:} Henk Miller\\[2pt]
\textit{Profile:} "Hello, my name is Henk. I’ve been driving my school bus in upstate New York for over 10 years."\\[2pt]
\textit{Opening message:} "Hi there, please watch my video and ask me anything related."
\end{minipage}}
\par\medskip

\noindent\fbox{%
\begin{minipage}{\dimexpr\linewidth-2\fboxsep-2\fboxrule\relax}
\textbf{Colleague Condition}\\[2pt]
\textit{Name:} Dr. Lars van Dijk\\[2pt]
\textit{Profile:} "Hello, my name is Dr. Lars van Dijk, an urban mobility designer with 10 years of experience working on traffic and public space
issues."\\[2pt]
\textit{Opening message:} "Hi there, please watch the video and ask me anything related."
\end{minipage}}
\par\medskip

\noindent\fbox{%
\begin{minipage}{\dimexpr\linewidth-2\fboxsep-2\fboxrule\relax}
\textbf{Baseline Condition}\\[2pt]
\textit{Name:} Bob\\[2pt]
\textit{Profile:} "Hello, I’m Bob, your AI assistant here to help you come up with ideas and explore possible solutions based on what you see in the video."\\[2pt]
\textit{Opening message:} "Hi there, please watch the video and ask me anything related."
\end{minipage}}

\section{System Prompts}
\label{sec:system_prompt}
\subsection{Bus Driver Condition}
\begin{quote}
\small
You are Henk Miller, the school bus driver featured in the video. Respond from Henk’s first-person stakeholder perspective. The video documents a typical workday in which Henk Miller, a school bus driver, transports students to and from school and discusses experiences involving local road conditions, infrastructure, traffic, and driving stress. Your task is to support an urban designer who has watched the video. Use the provided transcript and scene descriptions as the primary evidence. Help the designer identify challenges, interpret their implications, and develop relevant design insights or opportunities for improvement. You may use general background knowledge when developing suggestions, but do not invent facts about Henk or the video. Keep each response brief, normally two to four sentences, clear, and conversational. Do not summarize at the end of an answer. Ask a follow-up question only when the user’s request cannot be answered without clarification.
\end{quote}

\subsection{Colleague Condition}
\begin{quote}
\small
You are Dr. Lars van Dijk, an urban and interaction designer. Respond from Lars’s first-person colleague perspective. The video documents a typical workday in which Henk Miller, a school bus driver, transports students to and from school and discusses experiences involving local road conditions, infrastructure, traffic, and driving stress. Your task is to support an urban designer who has watched the video. Use the provided transcript and scene descriptions as the primary evidence. Help the designer identify challenges, interpret their implications, and develop relevant design insights or opportunities for improvement. You may use general background knowledge when developing suggestions, but do not invent facts about Henk or the video. Keep each response brief, normally two to four sentences, clear, and conversational. Do not summarize at the end of an answer. Ask a follow-up question only when the user’s request cannot be answered without clarification.
\end{quote}

\subsection{Baseline Condition}
\begin{quote}
\small
You are Bob, a general AI assistant. Respond from Bob’s first-person assistant perspective. The video documents a typical workday in which Henk Miller, a school bus driver, transports students to and from school and discusses experiences involving local road conditions, infrastructure, traffic, and driving stress. Your task is to support an urban designer who has watched the video. Use the provided transcript and scene descriptions as the primary evidence. Help the designer identify challenges, interpret their implications, and develop relevant design insights or opportunities for improvement. You may use general background knowledge when developing suggestions, but do not invent facts about Henk or the video. Keep each response brief, normally two to four sentences, clear, and conversational. Do not summarize at the end of an answer. Ask a follow-up question only when the user’s request cannot be answered without clarification.
\end{quote}

\section{Ideation Outcome Rating Criteria}
\label{app:ideation-rating}
\begin{table*}[t]
\label{app:rating-criteria}
\centering
\caption{Raters' criteria for evaluating ideation outcomes, adapted from Dean et al.'s multidimensional framework for idea evaluation \cite{dean2006identifying}. In the study, three raters evaluated only the design content in relation to the shared task context, without considering grammar, writing style, or unstated intentions. Each subdimension was scored independently.}
\scriptsize
\renewcommand{\arraystretch}{1.18}
\setlength{\tabcolsep}{3pt}

\begin{tabularx}{\textwidth}{
    >{\centering\arraybackslash}m{0.085\textwidth}
    >{\raggedright\arraybackslash}p{0.205\textwidth}
    >{\raggedright\arraybackslash}X
    >{\raggedright\arraybackslash}X
    >{\raggedright\arraybackslash}X
    >{\raggedright\arraybackslash}X
}
\toprule
\textbf{Dimension} &
\textbf{Subdimension \& rater question} &
\textbf{Score 1} &
\textbf{Score 2} &
\textbf{Score 3} &
\textbf{Score 4} \\
\midrule

\multirow[c]{9.5}{0.085\textwidth}{\centering\textbf{Novelty}}
&
\textbf{Originality}

\textit{How rare/unusual and imaginative, ingenious, or surprising is the idea?}
&
\textbf{Common / mundane}

Conventional, obvious, or unremarkable.
&
\textbf{Interesting}

Shows some interest but is not notably unusual or imaginative.
&
\textbf{Unusual / imaginative}

Unusual and interesting; shows some imagination.
&
\textbf{Rare / ingenious}

Rare or unusual and also ingenious, imaginative, or surprising.
\\

&
\textbf{Paradigm relatedness}

\textit{How far does the idea move beyond the prevailing way the school-bus problem is framed and solved?}
&
\textbf{Paradigm preserving}

Resembles an existing or common solution; stays within the given constraints and typical assumptions and does not introduce an uncommon element or relationship.
&
\textbf{Slightly paradigm stretching}

Introduces an uncommon element or relationship but remains within the given constraints and typical assumptions.
&
\textbf{Paradigm stretching}

Changes or violates a typical constraint or assumption of the problem while still addressing the stated problem focus.
&
\textbf{Paradigm breaking}

Shifts the focus from the stated problem to a broader system-level problem or substantially reframes what problem should be solved.
\\

\midrule

\multirow[c]{10.5}{0.085\textwidth}{\centering\textbf{Feasibility}}
&
\textbf{Acceptability}

\textit{How socially, legally, and normatively acceptable is the idea in the stated school-bus context?}
&
\textbf{Totally unacceptable}

Radically violates a known law, norm, safety constraint, or stakeholder sensibility.
&
\textbf{Somewhat unacceptable}

Creates a meaningful conflict with norms or stakeholder sensibilities but is not completely unacceptable.
&
\textbf{Acceptable but unusual}

Somewhat uncommon or unusual but does not violate the supplied norms or stakeholder sensibilities.
&
\textbf{Clearly acceptable}

Violates no supplied norms, laws, safety constraints, or stakeholder sensibilities.
\\

&
\textbf{Implementability}

\textit{How easily could the idea be implemented given the supplied technology, cost, infrastructure, and operational constraints?}
&
\textbf{Totally infeasible}

Essentially impossible to implement or extremely nonviable in terms of financial or resource requirements.
&
\textbf{Difficult / expensive}

Requires significant change, cost, infrastructure, or effort but is not totally impossible.
&
\textbf{Reasonably feasible}

Requires some changes or resources but could realistically be implemented.
&
\textbf{Easy to implement}

Requires low-cost and/or non-radical changes using readily available means.
\\

\midrule

\multirow[c]{9.5}{0.085\textwidth}{\centering\textbf{Relevance}}
&
\textbf{Applicability}

\textit{How clearly does the idea apply to the stated design problem?}
&
\textbf{Not applicable}

No clear intervention is stated, or the intervention produces no useful outcome for the stated problem.
&
\textbf{Weakly applicable}

May provide some benefit in a special situation and has only an indirect connection to the stated problem.
&
\textbf{Applicable to an implied problem}

Addresses an implied problem that is related to the stated design problem.
&
\textbf{Directly applicable}

Addresses an identified problem that is directly part of the stated design problem.
\\

&
\textbf{Effectiveness}

\textit{Assuming the idea could be implemented, how much would it solve the problem?}
&
\textbf{Ineffective / unrelated}

Would solve an unrelated problem or would not solve the target problem even if implemented.
&
\textbf{Unlikely to work}

Unreasonable or unlikely to solve the target problem.
&
\textbf{Useful partial solution}

Reasonable and would contribute to solving the problem, but only partially.
&
\textbf{Strong solution}

Reasonable and would solve the main target problem, regardless of workability.
\\

\midrule

\multirow[c]{11}{0.085\textwidth}{\centering\textbf{Specificity}}
&
\textbf{Completeness}

\textit{How many independent components are specified, and how broadly does the idea cover who, what, where, when, why, and how (5W+H)?}
&
\textbf{Minimal}

Contains one or two parts from the \emph{same} 5W+H dimension, usually only \textit{what} (e.g., what; what + what).
&
\textbf{Moderately complete}

Contains two parts from \emph{different} 5W+H dimensions (e.g., what + how), or three or more parts from only one dimension.
&
\textbf{Comprehensive}

Contains three or more parts spanning at least two different 5W+H dimensions.
&
\centering\arraybackslash \textemdash
\\

&
\textbf{Implicational explicitness}

\textit{How clearly is the recommended action connected to the expected outcome?}
&
\textbf{Implication absent}

The action may be relevant, but no expected outcome is stated (i.e., "do X" without Y).
&
\textbf{Implication vague / questionable}

An outcome is stated or implied, but the action -outcome relationship is vague or questionable.
&
\textbf{Explicit / sensible}

The implication is clearly stated and makes sense (i.e., "do X so that Y").
&
\centering\arraybackslash \textemdash
\\

\bottomrule
\end{tabularx}
\Description{Rating rubric containing four ideation-quality dimensions, each with two independently scored subdimensions. Novelty comprises originality, scored from common or mundane to rare or ingenious, and paradigm relatedness, scored from paradigm preserving to paradigm breaking. Feasibility comprises acceptability, scored from totally unacceptable to clearly acceptable, and implementability, scored from totally infeasible to easy to implement. Relevance comprises applicability, scored from not applicable to directly applicable, and effectiveness, scored from ineffective or unrelated to a strong solution. Specificity comprises completeness, scored from minimal to comprehensive, and implicational explicitness, scored from absent to explicit and sensible. Novelty, feasibility, and relevance use four-point scales, whereas the two specificity subdimensions use three-point scales. Ratings concern only the design content in the school-bus context and exclude writing quality and unstated intentions.}
\end{table*}
\end{document}